\documentclass[journal]{IEEEtran}
\usepackage{amsmath,amssymb,amsthm}
\usepackage{graphicx}
\usepackage{booktabs}
\usepackage{multirow}
\usepackage{algorithm}
\usepackage{algpseudocode}
\usepackage[hidelinks]{hyperref}

\newtheorem{proposition}{Proposition}
\newtheorem{remark}{Remark}

\title{Adaptive Greedy-Bayesian PSWF Channel Estimation for Far-Field Wavenumber-Bandlimited MIMO Channels}

\author{Xuan-Quy~Dao and Ngoc-Bich~Le%
\thanks{X.-Q.~Dao is with Eastern International University, Ho Chi Minh City, Vietnam (e-mail: quy.dao@eiu.edu.vn; ORCID: 0000-0001-5415-7538).}%
\thanks{N.-B.~Le is with Industrial University of Ho Chi Minh City, Ho Chi Minh City, Vietnam (e-mail: lengocbich@iuh.edu.vn).}}

\begin{document}
\maketitle

\begin{abstract}
Discrete prolate spheroidal sequences (DPSSs) are an efficient basis for wavenumber-bandlimited MIMO channels. A recent channel estimator based on prolate spheroidal wave functions (PSWF-CE) uses their concentration eigenvalues only to truncate the basis, which discards the information carried by weakly concentrated modes and leaves an error floor at high SNR. This paper proposes AG-PSWF-CE, an adaptive greedy-Bayesian estimator for far-field uniform linear arrays (ULAs) in which the eigenvalues serve three purposes. They form a Slepian prior on the complete DPSS basis, they guide a sequential pilot allocation by the marginal reduction of the posterior mean-square error, and they motivate core-to-boundary probes that estimate the unknown spatial bandwidth while measuring the dominant modes. On $12\times12$ ULAs, blind AG-PSWF-CE lowers the normalized mean-square error (NMSE) of the published PSWF-CE code by $3.7$ to $18.3$~dB at $0$ to $30$~dB SNR ($3.0$ to $17.0$~dB when both use the same bandwidth likelihood) in $39\%$ of its runtime. With known bandwidth it comes within $0.7$~dB of a genie-aided reference. A factorial ablation and non-adaptive controls identify the prior and the pilot design, rather than the bandwidth estimate, as the main sources of the gain. On 3GPP clustered delay line channels the gain is about $1$ to $4$~dB for line-of-sight and narrow-spread profiles and vanishes for wide-spread non-line-of-sight profiles. Eigenvalue-informed pilot design is therefore best suited to spatially concentrated far-field channels.
\end{abstract}
\begin{IEEEkeywords}
Electromagnetic information theory, prolate spheroidal wave functions, discrete prolate spheroidal sequences, holographic MIMO, XL-MIMO, pilot design, Bayesian channel estimation.
\end{IEEEkeywords}

\section{Introduction}
\label{sec:intro}

Holographic MIMO (H-MIMO) apertures~\cite{dardari2020communicating,sanguinetti2022wavenumber,wei2023tri,wei2024eit} and extremely large-scale MIMO (XL-MIMO) arrays~\cite{lu2023near,bjornson2024towards} are two of the routes by which sixth-generation (6G) systems try to approach the information limits of electromagnetic (EM) fields. The EM degrees of freedom of such apertures are the eigenmodes of the propagation operator, and their number is set by the space-bandwidth (Nyquist) number~\cite{franceschetti2017wave,bucci1987spatial,bucci1989degrees,miller2000communicating,poon2005degrees}. Slepian's prolate spheroidal wave functions (PSWFs) solve the corresponding concentration problem in the time-frequency setting~\cite{slepian1964prolate,landau1962prolate}, and random-field and correlated-scattering models in the wavenumber domain describe directional scattering by a compact wavenumber (angular) support and the resulting spatial correlation~\cite{poon2006impact,pizzo2020spatially,pizzo2022spatial,pizzo2022fourier,nam2014capacity}. To use these degrees of freedom, a transceiver must estimate a finite channel matrix from a limited number of pilots, usually without knowing the channel covariance.

Zhu, Tan, and Dai~\cite{zhu2024mimo} linked the continuous-space results to the finite channel matrices that transceivers estimate and proposed a PSWF channel estimator (PSWF-CE). Stage~1 estimates the wavenumber bandwidth by maximum likelihood from $\lfloor N_{\mathrm{P}}/4\rfloor$ isotropic random probes. Stage~2 sends discrete prolate spheroidal sequence (DPSS) pilots chosen at random among the modes whose concentration eigenvalue is at least $\varepsilon=0.1$, and the channel is then estimated by linear minimum mean-square error (LMMSE) filtering with an identity prior~\cite[Alg.~2]{zhu2024mimo}. The estimator is blind in the sense that it needs neither the covariance nor the width of the angular support (it still uses pilots), and its published code is our baseline.

The DPSS concentration eigenvalues measure how much of each spatial mode lies inside the channel band, and in the wavenumber-correlated model of~\cite{zhu2024mimo} they also measure, approximately and up to scale, how much channel power each mode carries (Section~\ref{sec:system}). PSWF-CE uses this information only to decide which modes to keep, and it loses the information at three points.
\begin{enumerate}
  \item \emph{Hard truncation with a flat prior.} Modes below $\varepsilon$ are never probed or estimated. For a $12\times12$ array with digital bandwidth $W=0.15$, three DPSSs per side are retained; the first discarded one ($\tilde\lambda_3=0.0115$) holds $0.64\%$ of $\mathrm{tr}(\mathbf{S}_W)$ per side, and the discarded 2D modes together hold $1.31\%$, so the normalized mean-square error (NMSE) cannot go below about $10\log_{10}0.0131\approx-18.8$~dB at any signal-to-noise ratio (SNR). Lowering $\varepsilon$ does not help by itself, because the flat prior then amplifies the noise in the weak transition modes (Section~\ref{sec:ablation}).
  \item \emph{Random pilot selection.} Pilots are drawn at random from the retained modes, regardless of the power they carry; the published code draws them with replacement, which leaves some 2D modes unprobed when $N_{\mathrm{P}}$ is small.
  \item \emph{Isotropic Stage-1 probing.} Random probes spread their energy over the whole wavenumber square. Little of it lands in a narrow channel band, so the bandwidth estimate suffers and the probes add little to the channel estimate.
\end{enumerate}

These limitations suggest that the DPSS eigenvalues should do more than set the dimension of the estimation subspace: they can also describe the prior uncertainty of each mode and guide the choice of pilots. The transition modes that a hard threshold removes carry channel information that is recoverable once the SNR is high enough, and the modes that it keeps do not contribute equally. A further difficulty is that the bandwidth, which determines the eigenvalues, is itself unknown. It has to be estimated without spending pilots that could otherwise contribute to the channel estimate.

We propose AG-PSWF-CE, which uses the eigenvalues at each of these points instead of discarding them. A Slepian prior gives each 2D mode a prior variance equal to the product of its transmit and receive eigenvalues, so weak modes are suppressed at low SNR and resolved at high SNR, and none of them is cut. A greedy schedule assigns each pilot to the mode with the largest predicted reduction of the posterior mean-square error (MSE). Core-to-boundary probes measure the band core, where every centred channel band has energy, and the band edge, which reveals the bandwidth; the core measurements are reused by the final estimate.

On $12\times12$ uniform linear arrays (ULAs), blind AG-PSWF-CE lowers the NMSE of the published blind PSWF-CE by $3.7$ to $18.3$~dB at $0$ to $30$~dB SNR ($3.0$ to $17.0$~dB with the same bandwidth likelihood) in $39\%$ of its runtime. With known bandwidth it comes within $0.7$~dB of a genie reference that knows the true covariance. Our contributions are:
\begin{itemize}
  \item An eigenvalue-weighted Slepian prior combined with a greedy pilot schedule removes the truncation floor (Sections~\ref{sec:prior}, \ref{sec:greedy} and~\ref{sec:main}). The schedule is optimal for mode-aligned rank-one pilots and a correct prior (Proposition~\ref{prop:greedy}), and with known bandwidth the NMSE at $30$~dB SNR is $-29.40$~dB, against about $-18.9$~dB for the truncated estimators.
  \item Core-to-boundary Stage-1 probes yield both the bandwidth estimate and measurements of the strongest modes at high SNR. They are the main source of the blind gain over random probes at moderate SNR ($3.5$ to $4.5$~dB at $10$~dB; Sections~\ref{sec:stage1}, \ref{sec:ablation} and~\ref{sec:bw}).
  \item Most of the improvement comes from the Slepian prior and from pilots that concentrate their energy in the band, while the bandwidth estimate pays off mainly at high SNR and for narrow bands. A $3\times2\times4$ factorial ablation and non-adaptive controls establish this attribution (Sections~\ref{sec:ablation} and~\ref{sec:gain}), and the gains hold on ray-cluster channels with up to $60\%$ covariance mismatch (Section~\ref{sec:robust}).
\end{itemize}

We consider far-field propagation and ULAs; near-field, planar and hybrid (phase-only) architectures are outside the scope of this paper. Within this scope we focus on the blind case, in which the channel bandwidth is unknown and must be inferred from the pilots themselves. A receiver that knew the support would first have to estimate the channel covariance or the angular spread, which costs additional training and has to be repeated whenever the scattering changes. The known-bandwidth version of the estimator is therefore used mainly to separate the loss due to bandwidth estimation from the loss due to the limited pilot budget. The blind estimator still assumes that the SNR is known and that the support is centred at zero; Sections~\ref{sec:snrerr} and~\ref{sec:ext} examine both assumptions.

The rest of the paper is organized as follows. Section~\ref{sec:related} reviews related work. Section~\ref{sec:system} presents the array and channel models and the discrete Slepian structure on which the estimator relies. Section~\ref{sec:method} develops AG-PSWF-CE: the Slepian prior, the greedy pilot schedule and the core-to-boundary probes. Section~\ref{sec:results} reports the numerical results, from the main comparison and the ablation to robustness tests, 3GPP channels, rate and runtime. Section~\ref{sec:limits} discusses the findings and their limitations, and Section~\ref{sec:conclusion} concludes the paper. The appendices give the simulation details and additional control experiments.

\section{Related Work}
\label{sec:related}

\emph{Electromagnetic information theory (EIT) and the capacity of continuous apertures.} The spatial degrees of freedom of scattered fields are set by the space-bandwidth number~\cite{bucci1987spatial,bucci1989degrees,miller2000communicating,poon2005degrees,poon2006impact}, and PSWFs are the optimal basis for the analogous time-frequency concentration problem~\cite{slepian1964prolate,landau1962prolate}. Surveys combine Green's-function models with capacity analysis for H-MIMO~\cite{wei2024eit} and link electromagnetic and circuit modelling to array processing for ultra-massive MIMO~\cite{bjornson2024towards}. Zhu et al.~\cite{zhu2024mimo} show that the discrete capacity is bounded by a PSWF bound for the continuous aperture, and~\cite{wan2023can} shows that the mutual information of discretized transceivers converges to that of continuous ones, with half-wavelength spacing almost achieving the continuous-aperture value.

\emph{Slepian bases in channel estimation.} DPSSs are an established reduced-rank basis for bandlimited channels. Zemen and Mecklenbr\"auker~\cite{zemen2005time} use a Slepian basis expansion to estimate time-variant channels with a bandlimited Doppler spectrum, the temporal counterpart of the spatial problem studied here. Davenport and Wakin~\cite{davenport2012compressive} use DPSS bases for compressive sensing of bandlimited signals. In XL-MIMO, a DPSS eigen-codebook needs a smaller dictionary and leaks less than conventional codebooks~\cite{liu2023dpss}. H-MIMO channels are modelled in the wavenumber domain by Fourier plane-wave expansions~\cite{pizzo2022fourier}, estimators built on harmonic expansions use this structure~\cite{guo2024wavenumber}, and~\cite{kolomvakis2024mutual} finds that neglecting the mutual coupling degrades minimum mean-square error (MMSE) estimation. Without any covariance knowledge, the conservative (isotropic) reduced-subspace least squares (RS-LS) estimator~\cite{demir2022channel} works in a reduced-rank subspace fixed by the array geometry rather than by user-specific statistics. For a $\lambda_c/2$-spaced ULA the visible wavenumber region spans the whole space, so conservative RS-LS reduces to least squares, which needs $N_tN_r$ pilot slots; its regularized form is the identity prior of~\cite{zhu2024mimo}, and its restriction to a known support is our known-$\mathcal{A}$ PSWF-CE baseline.

\emph{Optimal training for correlated MIMO.} When the channel covariance is known, the MSE-optimal training signals for LMMSE estimation are aligned with its eigenvectors and their power follows a water-filling rule~\cite{kotecha2004transmit,biguesh2006training}. Our greedy schedule applies the same idea under two extra constraints: every pilot slot uses one unit-norm rank-one precoder and combiner pair, and the allocation is integer. Our prior comes from the Slepian structure of the bandlimited model, not from a measured covariance.

\emph{Closest work.} Relative to PSWF-CE~\cite{zhu2024mimo}, AG-PSWF-CE changes the prior, the pilot allocation and the Stage-1 probes. It keeps the LMMSE estimator and the Gaussian form of the bandwidth likelihood but scales the likelihood covariance differently (Section~\ref{sec:stage1}); Section~\ref{sec:gain} measures what this difference is worth. Table~\ref{tab:novelty} lists what is taken from prior work and what is new. The Slepian eigenstructure, covariance-aligned training and incremental (greedy) allocation of a single resource~\cite{fox1966discrete} are known principles, and Proposition~\ref{prop:greedy} applies the last of them to a restricted pilot class. 

\emph{What is new.} The contribution is thus not the Slepian prior or the greedy allocation taken separately, but an integrated blind estimator in which the same DPSS eigenvalues describe the uncertainty of each spatial mode, guide the sequential pilot allocation and motivate the bandwidth probes. Unlike a threshold-based design, it keeps the complete DPSS basis, so weakly concentrated modes are recovered progressively as the SNR increases. The core-to-boundary probes, which are new, link bandwidth inference to channel acquisition, because their measurements are reused in the final LMMSE estimate. The factorial ablation of Section~\ref{sec:ablation} then attributes the gain to the individual components.

\begin{table}[t]
  \centering
  \caption{Position relative to prior work}
  \label{tab:novelty}
  \footnotesize
  \resizebox{\columnwidth}{!}{\begin{tabular}{@{}lccccc@{}}
    \toprule
    & Slepian & Cov.-aware & Bandwidth & Integer mode & Blind \\
    & eigenstructure & training & probes & scheduling & estimator \\
    \midrule
    Slepian basis expansion~\cite{zemen2005time} & \checkmark & & & & \\
    Optimal training~\cite{kotecha2004transmit,biguesh2006training} & & \checkmark & & & \\
    PSWF-CE~\cite{zhu2024mimo} & \checkmark & & random & & \checkmark \\
    AG-PSWF-CE (this work) & \checkmark & \checkmark$^{\ast}$ & core-to-boundary & \checkmark$^{\dagger}$ & \checkmark \\
    \bottomrule
  \end{tabular}}\\[2pt]
  {\scriptsize $^{\ast}$With the Slepian prior in place of a known covariance. $^{\dagger}$Classical greedy allocation, exact only for mode-aligned pilots and a correct prior.}
\end{table}

\section{System Model}
\label{sec:system}

\subsection{Continuous-Space and Discrete Array Models}
Consider a narrowband link between the linear apertures $\mathbf{L}_t=[-L_t/2,L_t/2]$ and $\mathbf{L}_r=[-L_r/2,L_r/2]$~\cite{poon2005degrees,zhu2024mimo}:
\begin{equation}
  Y(q)=\int_{\mathbf{L}_t}h(q,p)X(p)\,\mathrm{d}p+Z(q),\qquad q\in\mathbf{L}_r,
  \label{eq:cont_model}
\end{equation}
where $\mathbb{E}[\int|X(p)|^2\mathrm{d}p]\le P_{\mathrm{T}}$, $Z$ is white Gaussian noise with intensity $\sigma_z^2$, and $h$ defines a Hilbert-Schmidt operator $T_h$. Port-based arrays $\phi_t^{(N_t)}:\mathbb{C}^{N_t}\to\mathcal{L}^2(\mathbf{L}_t)$ and $\phi_r^{(N_r)}:\mathcal{L}^2(\mathbf{L}_r)\to\mathbb{C}^{N_r}$ give
\begin{equation}
  \mathbf{y}=\mathbf{H}\mathbf{x}+\mathbf{z},\qquad \mathbf{H}=\phi_r^{(N_r)}\circ T_h\circ\phi_t^{(N_t)}\in\mathbb{C}^{N_r\times N_t},
  \label{eq:disc_model}
\end{equation}
with $\mathbf{z}\sim\mathcal{CN}(\mathbf{0},\sigma_z^2\mathbf{I})$.

\subsection{Wavenumber-Correlated Channel}
For linear apertures, propagating far-field plane waves have normalized wavenumbers $\alpha\in[-1,1]$ at the transmitter and $\beta\in[-1,1]$ at the receiver, so $(\beta,\alpha)\in[-1,1]^2$; this is the one-dimensional case of the plane-wave expansion in~\cite{pizzo2022fourier}. As in~\cite{nam2014capacity,zhu2024mimo}, the wavenumber spectrum $\tilde h(\beta,\alpha)$ is supported on $\mathcal{A}_r\times\mathcal{A}_t$ with
\begin{equation}
  \mathbb{E}[\tilde h(\beta,\alpha)\tilde h^*(\beta',\alpha')]=\frac{\sigma_{\tilde h}^2}{\Gamma_t\Gamma_r}\mathrm{sinc}\!\Big(\frac{\alpha-\alpha'}{\Gamma_t}\Big)\mathrm{sinc}\!\Big(\frac{\beta-\beta'}{\Gamma_r}\Big),
  \label{eq:wavenumber_corr}
\end{equation}
where $\Gamma$ is the correlation width in the wavenumber domain and $\mathrm{sinc}(x)\triangleq\sin(\pi x)/(\pi x)$.

\subsection{Discrete Slepian Structure}
For a $\lambda_c/2$-spaced ULA and support $\mathcal{A}=[c_0-W_{\mathrm{w}}/2,\,c_0+W_{\mathrm{w}}/2]$, the spatial frequencies fill a digital band of width $W=W_{\mathrm{w}}/2$ centred at $c_0/2$. For $c_0=0$, the sequences most concentrated in this band are the DPSSs~\cite{slepian1978discrete}
\begin{equation}
  \mathbf{S}_{W}\mathbf{\Phi}=\mathbf{\Phi}\mathbf{\Lambda},\qquad [\mathbf{S}_W]_{mn}=W\,\mathrm{sinc}(W(m-n)),
  \label{eq:dpss_eig}
\end{equation}
with $\mathbf{\Lambda}=\mathrm{diag}(\tilde\lambda_0,\dots,\tilde\lambda_{N-1})$ and $1>\tilde\lambda_0\ge\dots\ge\tilde\lambda_{N-1}>0$. The concentration eigenvalue $\tilde\lambda_n$ is the fraction of the energy of the $n$-th DPSS that lies inside the band. A few \emph{core modes} have $\tilde\lambda_n$ close to one, a few \emph{transition modes} have intermediate values, and the rest lie almost entirely outside the band. For $c_0\neq0$ the basis is modulated by $\mathrm{diag}(e^{-\jmath\pi kc_0})$.

The eigenvalues matter for estimation because they also describe the channel. If $\Gamma$ is small, the wavenumber components in~\eqref{eq:wavenumber_corr} are nearly uncorrelated, the channel is nearly stationary across the array, and the spatial covariance on each side is close to a scaled $\mathbf{S}_W$; each DPSS then carries channel power in proportion to its eigenvalue. In the nominal setting of Section~\ref{sec:results} ($\Gamma=0.05$, $N=12$), the relative Frobenius error between the true covariance and the best scaled $\mathbf{S}_W$ is $3.1\%$. A larger $\Gamma$ correlates the components and makes the channel non-stationary: on a $12$-element side the per-element power ranges from $0.023$ to $0.41$ for $\Gamma=0.15$ and from $0.017$ to $0.61$ for $\Gamma=0.25$, against $0.25$ for every element when $\Gamma=0.05$, and for $\Gamma=0.25$ the covariance error grows to $68\%$. The close match at small $\Gamma$ motivates the prior of Section~\ref{sec:method}.

The Slepian covariance is therefore a structured approximation, not an exact model of the channel covariance. It is accurate up to scale when the angular power spectrum is roughly flat over the support and the wavenumber components are weakly correlated; the eigenvalues then order the modes by their expected power. For strongly clustered or non-uniform scattering this correspondence weakens, and the resulting prior mismatch is an inherent limitation of the approach. The prior can still be useful under mismatch, because the LMMSE needs only a reasonable ranking of strong and weak modes to suppress noise where little power is expected. Sections~\ref{sec:robust} and~\ref{sec:cdl} test this with correlated wavenumber components, non-flat and skewed spectra, and 3GPP clustered delay line (CDL) channels~\cite{3gpp38901}.

Throughout, $\mathrm{SNR}=\rho=P_{\mathrm{T}}/\sigma_z^2$ is the transmit SNR with $P_{\mathrm{T}}=1$, and every pilot slot uses unit-norm $\mathbf{v}_i,\mathbf{w}_i$. As in the code of~\cite{zhu2024mimo}, the channel is normalized so that $\mathrm{tr}(\mathbf{C})$ per side equals the number of $\varepsilon$-retained DPSSs: $3$ in the nominal $12\times12$ model, i.e., $\mathbb{E}\|\mathbf{H}\|_{\mathrm{F}}^2=\mathrm{tr}(\mathbf{C}^{\mathrm{T}}\otimes\mathbf{C})=9$, and $5$ for $24\times24$.

\section{Proposed AG-PSWF-CE}
\label{sec:method}

AG-PSWF-CE uses the concentration eigenvalues of the DPSS basis at each of the three steps where PSWF-CE discards them. The first component (Section~\ref{sec:prior}) turns the eigenvalues into prior variances instead of a hard threshold. These variances then predict how much each pilot reduces the posterior MSE, and the second component (Section~\ref{sec:greedy}) allocates the pilots by this reduction. Finally, the bandwidth is estimated from probes placed in the band core, where every centred channel band has energy, and at the band edge, where the eigenvalues change with $W$ (Section~\ref{sec:stage1}). All three components share the pilot model and the LMMSE solver below; Algorithm~\ref{alg:ag} summarizes the estimator.

\subsection{Pilot Model and Kronecker LMMSE Solver}
In pilot slot $i$ the transmitter applies a unit-norm precoder $\mathbf{v}_i$ and the receiver a unit-norm combiner $\mathbf{w}_i$:
\begin{equation}
  y_i=\sqrt{P_{\mathrm{T}}}\,\mathbf{w}_i^{\mathrm{H}}\mathbf{H}\mathbf{v}_i+z_i=\sqrt{P_{\mathrm{T}}}(\mathbf{v}_i^{\mathrm{T}}\otimes\mathbf{w}_i^{\mathrm{H}})\mathbf{h}+z_i,
  \label{eq:pilot_model}
\end{equation}
with $\mathbf{h}=\mathrm{vec}(\mathbf{H})$. With the rows $\mathbf{v}_i^{\mathrm{T}}\otimes\mathbf{w}_i^{\mathrm{H}}$ stacked into $\mathbf{B}$, the LMMSE estimate for a prior covariance $\mathbf{C}_{\mathbf{h}}$ is
\begin{equation}
  \hat{\mathbf{h}}=\sqrt{P_{\mathrm{T}}}\,\mathbf{C}_{\mathbf{h}}\mathbf{B}^{\mathrm{H}}\big(P_{\mathrm{T}}\mathbf{B}\mathbf{C}_{\mathbf{h}}\mathbf{B}^{\mathrm{H}}+\sigma_z^2\mathbf{I}\big)^{-1}\mathbf{y}.
  \label{eq:mmse}
\end{equation}
For a separable prior $\mathbf{C}_{\mathbf{h}}=\mathbf{C}_t^{\mathrm{T}}\otimes\mathbf{C}_r$, the identities
\begin{align}
  [\mathbf{B}\mathbf{C}_{\mathbf{h}}\mathbf{B}^{\mathrm{H}}]_{ij}&=(\mathbf{v}_i^{\mathrm{T}}\mathbf{C}_t^{\mathrm{T}}\mathbf{v}_j^*)(\mathbf{w}_i^{\mathrm{H}}\mathbf{C}_r\mathbf{w}_j),\label{eq:bilinear_gram}\\
  \mathrm{unvec}(\mathbf{C}_{\mathbf{h}}\mathbf{B}^{\mathrm{H}}\mathbf{a})&=\mathbf{C}_r\mathbf{W}\mathrm{diag}(\mathbf{a})\mathbf{V}^{\mathrm{H}}\mathbf{C}_t\label{eq:bilinear_unvec}
\end{align}
avoid any $N_tN_r\times N_tN_r$ matrix and cut the cost from $\mathcal{O}(N_t^2N_r^2N_{\mathrm{P}})$ to $\mathcal{O}((N_t^2+N_r^2)N_{\mathrm{P}}+N_{\mathrm{P}}^3)$.

As in~\cite{zhu2024mimo}, each slot yields one scalar: the transmitter and the receiver each apply one beamformer with amplitude and phase control (a fully digital receiver with $N_r$ outputs per slot is not considered). Because the Stage-2 precoders depend on $\hat W$, the receiver feeds back one index of the $35$-point bandwidth grid ($6$~bits) per coherence block, the same feedback as the published code of the blind PSWF-CE of~\cite{zhu2024mimo}, which uses a $38$-point grid.

\subsection{Component 1: Eigenvalue-Weighted Slepian Prior}
\label{sec:prior}
PSWF-CE probes only the DPSSs with $\tilde\lambda_n\ge\varepsilon$ and uses an identity prior~\cite{zhu2024mimo}. Our baselines with known support restrict this prior to the retained subspace, $\mathbf{C}_{\mathbf{h}}=\mathbf{P}_\varepsilon^{\mathrm{T}}\otimes\mathbf{P}_\varepsilon$ with $\mathbf{P}_\varepsilon$ the projector onto these DPSSs; the published code applies it to all $N_tN_r$ entries. Either way, a mode is treated as fully present or absent, so the transition modes below $\varepsilon$ are never estimated and set the NMSE floor of Section~\ref{sec:intro}. We therefore keep the full basis of the (estimated) band $\hat W$ and weight each mode by its eigenvalue:
\begin{equation}
  \mathbf{C}_{\mathbf{h}}^{\mathrm{AG}}=\mathbf{S}_{\hat W,t}^{\mathrm{T}}\otimes\mathbf{S}_{\hat W,r}=(\mathbf{\Phi}_t\mathbf{\Lambda}_t\mathbf{\Phi}_t^{\mathrm{H}})^{\mathrm{T}}\otimes(\mathbf{\Phi}_r\mathbf{\Lambda}_r\mathbf{\Phi}_r^{\mathrm{H}}),
  \label{eq:ag_prior}
\end{equation}
so the 2D mode $(a,b)$ has prior variance $\gamma_{ab}=\tilde\lambda_{t,a}\tilde\lambda_{r,b}$. We call~\eqref{eq:ag_prior} the Slepian prior. After one pilot on mode $(a,b)$, the LMMSE scales the measurement by $\rho\gamma_{ab}/(1+\rho\gamma_{ab})$. Core modes pass almost unchanged. Transition modes are suppressed at low SNR, where their measurements are mostly noise, and resolved at high SNR, where they would otherwise set the floor. Nothing is truncated. For small $\Gamma$ the model covariance is a scaled $\mathbf{S}_W^{\mathrm{T}}\otimes\mathbf{S}_W$, so~\eqref{eq:ag_prior} is a covariance estimate with a single parameter: ``no covariance knowledge'' in this paper means that only $W$ is estimated.

The prior is not rescaled. In the nominal model $\mathrm{tr}(\mathbf{S}_W)=N W=1.8$ per side while the channel has trace $3$ per side, so the prior under-scales the channel power by $2.2$~dB per side and by $10\log_{10}(9/3.24)=4.4$~dB for the full Kronecker covariance. Section~\ref{sec:gain} shows that correcting this scale, even with the true power, gains less than $1$~dB.

\subsection{Component 2: Greedy Marginal-MSE Pilot Scheduling}
\label{sec:greedy}
With a non-uniform prior, spreading the pilots evenly over a fixed set of modes is no longer the right choice. A pilot on a mode with a small prior variance, or on a mode that has already been measured, reduces the error less than a pilot on a strong mode that has not been measured yet. For mode-aligned pilots this trade-off has a closed form.
\begin{proposition}
\label{prop:greedy}
Assume (a) $\mathbf{C}_{\mathbf{h}}=\sum_{a,b}\gamma_{ab}\,\mathbf{u}_{ab}\mathbf{u}_{ab}^{\mathrm{H}}$ with orthonormal $\mathbf{u}_{ab}=\boldsymbol{\phi}_{t,a}^*\otimes\boldsymbol{\phi}_{r,b}$, and (b) every pilot is mode-aligned, i.e., $(\mathbf{v}_i,\mathbf{w}_i)=(\boldsymbol{\phi}_{t,a},\boldsymbol{\phi}_{r,b})$ for some $(a,b)$. If mode $(a,b)$ receives $k_{ab}$ pilots, the LMMSE error (the posterior MSE for a Gaussian prior) is
\begin{equation}
  \mathrm{MSE}(\mathbf{k})=\sum_{a,b}\frac{\gamma_{ab}}{1+\rho\gamma_{ab}k_{ab}},
  \label{eq:mode_mse}
\end{equation}
and choosing, in each slot, the mode with the largest marginal reduction
\begin{equation}
  \Delta_{ab}(k)=\frac{\rho\gamma_{ab}^2}{(1+\rho\gamma_{ab}k)(1+\rho\gamma_{ab}(k+1))}
  \label{eq:marginal_gain}
\end{equation}
minimizes~\eqref{eq:mode_mse} over all integer allocations with $\sum k_{ab}=N_{\mathrm{P}}$.
\end{proposition}
\begin{proof}
Under (a) and (b), measurements of different modes are independent, so after $k$ observations with SNR $\rho$ the posterior variance of mode $(a,b)$ is $(\gamma_{ab}^{-1}+\rho k)^{-1}$, which gives~\eqref{eq:mode_mse}. Each term is strictly decreasing and convex in $k$, so its decrements $\Delta_{ab}(k)$ do not increase with $k$. For a separable objective with non-increasing decrements, repeatedly taking the largest available decrement collects the $N_{\mathrm{P}}$ largest elements of the multiset $\{\Delta_{ab}(k)\}_{a,b,k}$. No other allocation has a larger total decrement, because swapping a taken decrement for one that was not taken cannot increase the total.
\end{proof}

Proposition~\ref{prop:greedy} is an instance of the classical incremental (marginal) allocation of a single resource~\cite{fox1966discrete}, applied to mode-aligned pilots. It explains how the greedy schedule behaves. At low SNR $\Delta_{ab}(0)\approx\rho\gamma_{ab}^2$, so the pilots go to the core modes. At high SNR a core mode that has been measured once has $\Delta\approx(2\rho)^{-1}$, so later pilots move to the transition modes that the $\varepsilon$-truncated design never probes. 

The optimality in Proposition~\ref{prop:greedy} holds only for mode-aligned rank-one pilots and an exactly specified prior covariance. It is not a global optimality guarantee for the complete AG-PSWF-CE algorithm. In the blind setting the DPSSs belong to $\hat W$ instead of $W$, and the Stage-1 probes, which are DPSSs of $W_{\mathrm{ref}}$, are in general not eigenmodes of the estimated covariance, so assumption~(b) is violated. The count-initialized greedy schedule is then a heuristic that approximates an allocation based on the exact posterior. The same applies to a mismatched prior. Section~\ref{sec:sched} compares the NMSE of this schedule with that of an exact-posterior scheduler, Section~\ref{sec:rate} compares their runtimes, and Section~\ref{sec:main} adds a genie reference.

\subsection{Component 3: Core-to-Boundary Stage-1 Probing}
\label{sec:stage1}
When $W$ is unknown, Stage~1 of PSWF-CE spends $\lfloor N_{\mathrm{P}}/4\rfloor$ random probes on estimating $W$ by Gaussian maximum likelihood, and these probes put little energy into a narrow channel band (Section~\ref{sec:intro}). We instead probe with the DPSSs of a fixed reference band $W_{\mathrm{ref}}=0.20$. We call this design \emph{core-to-boundary probes}. It exploits the fact that low- and higher-order DPSSs react differently to a change of the channel band.

Let $q_n(W)=\boldsymbol{\phi}_n^{\mathrm{ref}\,\mathrm{H}}\mathbf{S}_W\boldsymbol{\phi}_n^{\mathrm{ref}}$ be the fraction of the energy of the $n$-th probe sequence that lies inside a centred band of width $W$; at $W=W_{\mathrm{ref}}$ it equals the concentration eigenvalue. Under the Slepian model the received signal power of probe pair $(a,b)$ is proportional to $q_a(W)q_b(W)$. For $N=12$, the lowest-order sequence is concentrated at the centre of the band, and $q_0$ changes only from $0.96$ to $1.00$ when $W$ grows from $0.15$ to $0.25$. The pairs $(0,0),(1,1),(0,1),(1,0)$ are therefore measured at high in-band SNR over most of the bandwidth range and serve the final estimate directly. Higher-order sequences lie in the transition region of the Slepian spectrum. Over the same change of $W$, $q_2$ grows from $0.17$ to $0.72$ and $q_3$ from $0.03$ to $0.27$, so the expected signal power of the pairs $(2,2)$ and $(3,3)$ rises by $12.6$ and $20.4$~dB, against $0.4$~dB for $(0,0)$. These measurements carry most of the information about the band edge. For narrow bands the roles shift: at $W=0.05$ only $q_0=0.48$ is large, and $q_1$ (from $0.05$ to $0.29$ between $W=0.05$ and $0.10$) becomes the sensitive term. Combining both groups gives strong channel measurements and bandwidth-sensitive observations within one budget. The bandwidth estimate is
\begin{equation}
  \hat W=\arg\max_{W}\big\{-\mathbf{y}_1^{\mathrm{H}}\mathbf{C}_{W}^{-1}\mathbf{y}_1-\log\det\mathbf{C}_{W}\big\},
  \label{eq:map_bw}
\end{equation}
where $\mathbf{C}_W=P_{\mathrm{T}}(\mathbf{V}_1^{\mathrm{T}}\mathbf{S}_{W}^{\mathrm{T}}\mathbf{V}_1^*)\odot(\mathbf{W}_1^{\mathrm{H}}\mathbf{S}_{W}\mathbf{W}_1)+\sigma_z^2\mathbf{I}$. As for the prior, $\mathbf{S}_W$ is not rescaled: its diagonal $W$ underestimates the channel energy, which biases $\hat W$ upwards. The published code of~\cite{zhu2024mimo} instead uses a unit-diagonal sinc covariance scaled to the channel energy, which it assumes known. Because AG-PSWF-CE does not truncate, a slightly too-wide band costs little, and the upward bias acts as a bandwidth margin; Section~\ref{sec:gain} measures what this difference is worth by running AG-PSWF-CE with the energy-scaled likelihood.

Stage~1 uses $N_{\mathrm{P},1}=\min\{\max(6,\lfloor N_{\mathrm{P}}/5\rfloor),\,N_{\mathrm{P}}-1\}$ probes, so the algorithm is defined for $N_{\mathrm{P}}\ge2$ and uses at least six probes for $N_{\mathrm{P}}\ge7$. The Stage-1 measurements are reused in the final LMMSE, so few of them are spent on bandwidth estimation alone. With $N_{\mathrm{P}}=10$, for example, Stage~1 takes $6$ of the $10$ pilots, but four of them, $(0,0),(0,1),(1,0),(1,1)$, are the first four modes that the greedy schedule picks at $10$~dB from zero counts; only the two edge probes serve the bandwidth estimate alone.

Stage~2 continues the greedy schedule from a count table that already holds one count for each index pair $(a,b)$ probed in Stage~1 (count initialization). This treats a $W_{\mathrm{ref}}$-DPSS as the $\hat W$-DPSS with the same index. The approximation affects only the allocation, since the final LMMSE uses the actual measurement vectors; it is accurate when $W_{\mathrm{ref}}\ge\hat W$ and degrades when $W_{\mathrm{ref}}$ is much smaller than the true band (Section~\ref{sec:sched}). For arrays with fewer than six elements per side the probe indices are clipped to $N-1$, and for $N_{\mathrm{P},1}>10$ the probe list repeats (Algorithm~\ref{alg:ag}).

\begin{algorithm}[t]
  \caption{Blind AG-PSWF-CE}
  \label{alg:ag}
  \small
  \begin{algorithmic}[1]
    \Require $N_t,N_r$; pilot budget $N_{\mathrm{P}}\ge2$; SNR $\rho$; $W_{\mathrm{ref}}=0.20$
    \Ensure $\hat{\mathbf{H}}$, $\hat W$
    \Statex \textit{Stage 1: core-to-boundary probing}
    \State $N_{\mathrm{P},1}\gets\min\{\max(6,\lfloor N_{\mathrm{P}}/5\rfloor),N_{\mathrm{P}}-1\}$
    \State $\{\boldsymbol{\phi}^{\mathrm{ref}}_{n}\}\gets$ DPSSs of $W_{\mathrm{ref}}$
    \State $\mathcal{P}\gets\big((0,0),(1,1),(0,1),(1,0),(2,2),$
    \Statex \hspace{\algorithmicindent}\hspace{2.1em}$(3,3),(2,1),(1,2),(4,4),(5,5)\big)$
    \For{$i=1,\dots,N_{\mathrm{P},1}$}
      \State $(a,b)\gets\mathcal{P}[(i-1)\bmod 10]$
      \State send $(\mathbf{v}_i,\mathbf{w}_i)=(\boldsymbol{\phi}^{\mathrm{ref}}_{t,\min(a,N_t-1)},\boldsymbol{\phi}^{\mathrm{ref}}_{r,\min(b,N_r-1)})$; record $y_i$
    \EndFor
    \State $\hat W\gets$ maximizer of~\eqref{eq:map_bw} over $35$ grid points in $[0.06,0.40]$
    \Statex \textit{Stage 2: greedy marginal-MSE scheduling}
    \State $\{\boldsymbol{\phi}_n,\tilde\lambda_n\}\gets$ DPSSs of $\hat W$; $\gamma_{ab}\gets\tilde\lambda_{t,a}\tilde\lambda_{r,b}$
    \State $k_{ab}\gets$ number of Stage-1 probes with index pair $(a,b)$
    \For{$i=N_{\mathrm{P},1}+1,\dots,N_{\mathrm{P}}$}
      \State $(a^*,b^*)\gets\arg\max_{a,b}\Delta_{ab}(k_{ab})$ \Comment{\eqref{eq:marginal_gain}}
      \State send $(\boldsymbol{\phi}_{t,a^*},\boldsymbol{\phi}_{r,b^*})$; record $y_i$; $k_{a^*b^*}\gets k_{a^*b^*}+1$
    \EndFor
    \Statex \textit{Estimation}
    \State $\hat{\mathbf{H}}\gets$ LMMSE~\eqref{eq:mmse} from all $N_{\mathrm{P}}$ measurements with prior~\eqref{eq:ag_prior}, via~\eqref{eq:bilinear_gram} and~\eqref{eq:bilinear_unvec}
  \end{algorithmic}
\end{algorithm}

\emph{Complexity.} For a grid of $G=35$ points and $N=\max(N_t,N_r)$, the bandwidth likelihood costs $\mathcal{O}(G(N^2N_{\mathrm{P},1}+N_{\mathrm{P},1}^3))$ since $\mathbf{S}_W$ is evaluated in closed form, and the two DPSS eigendecompositions (for $W_{\mathrm{ref}}$ and $\hat W$) cost $\mathcal{O}(N^3)$; all $G$ bases can also be precomputed offline at a cost of $\mathcal{O}(GN^3)$. Scheduling costs $\mathcal{O}(N_{\mathrm{P}}N_tN_r)$, or $\mathcal{O}(N_tN_r+N_{\mathrm{P}}\log N_tN_r)$ with a heap, and the LMMSE $\mathcal{O}((N_t^2+N_r^2)N_{\mathrm{P}}+N_{\mathrm{P}}^3)$. The exact-posterior scheduler of Section~\ref{sec:sched} costs $\mathcal{O}(N_t^3N_r^3)$ per pilot.

\begin{remark}[What the method assumes]
\label{rem:assume}
AG-PSWF-CE does not need $\mathbf{C}_{\mathbf{h}}$, and its blind form does not need $W$. It does assume (i) a known SNR $\rho$ for the schedule and the LMMSE, (ii) a support centred at zero, and (iii) a roughly flat angular spectrum with nearly uncorrelated wavenumber components, so that $\mathbf{S}_W$ is a good stand-in for the covariance. Much of the gain over the identity prior comes from (iii). Sections~\ref{sec:robust}, \ref{sec:snrerr} and~\ref{sec:ext} test what happens when (iii), (i) or (ii) fails. Assumption~(ii) is shared with the blind PSWF-CE of~\cite{zhu2024mimo}.
\end{remark}

\section{Numerical Results}
\label{sec:results}

The experiments answer three questions in turn: how much AG-PSWF-CE improves on the published PSWF-CE (Section~\ref{sec:main}), which component produces the gain in which regime (Sections~\ref{sec:ablation} to~\ref{sec:sched}), and where the gain holds beyond the nominal model (Sections~\ref{sec:robust} to~\ref{sec:arrays}).

\subsection{Setup and Baselines}
Unless stated otherwise we use $\lambda_c/2$-spaced $12\times12$ ULAs, $\mathcal{A}_t=\mathcal{A}_r=[-0.15,0.15]$ (wavenumber width $W_{\mathrm{w}}=0.30$, digital bandwidth $W=0.15$), $\Gamma=0.05$ and $N_{\mathrm{P}}=40$ ($N_{\mathrm{P}}/N_tN_r=27.8\%$), as in~\cite{zhu2024mimo}. Channels are drawn from~\eqref{eq:wavenumber_corr} and normalized as described in Section~\ref{sec:system}. Since the normalized channel energy changes with $W$ while the noise variance is fixed, the effective SNR also changes with $W$: relative to the nominal model it is $-9.5$~dB for $W=0.05$ and $+2.5$~dB for $W=0.25$. Comparisons across $W$ at the same nominal SNR (Fig.~\ref{fig:robust}, Tables~\ref{tab:bw} and~\ref{tab:sched}) include this effect; the test with a random bandwidth in Section~\ref{sec:gain} fixes the channel energy instead.

We report $\mathrm{NMSE}=\mathbb{E}[\|\mathbf{H}-\hat{\mathbf{H}}\|_{\mathrm{F}}^2/\|\mathbf{H}\|_{\mathrm{F}}^2]$, i.e., the mean of the per-trial error ratios, taken in the linear domain and then converted to dB. All estimators see the same channel and noise realizations (paired design). Each point uses $500$ paired trials unless stated otherwise; Appendix~\ref{app:setup} lists the trial counts of the other experiments, the validation of our port of the baseline and the confidence-interval widths of each table. Uncertainty is given by $95\%$ bootstrap confidence intervals (CIs) with $2000$ resamples: we resample whole trials (pairs, for gains), recompute the aggregate NMSE of each method in the linear domain on every draw and only then convert to dB.

Our SNR is a transmit SNR with $\mathbb{E}\|\mathbf{H}\|_{\mathrm{F}}^2=9$, whereas the code of~\cite{zhu2024mimo} normalizes every channel entry to unit energy; on $12\times12$ arrays our SNR axis thus sits $10\log_{10}(144/9)=12.04$~dB above theirs. Their simulations span $-10$ to $20$~dB, i.e., $2$ to $32$~dB on our axis, so we sweep $-10$ to $30$~dB.

We compare the following estimators.
\begin{itemize}
  \item Blind PSWF-CE~\cite[Alg.~2]{zhu2024mimo}: the method \texttt{MIMO-BWest-PSWF} of the MATLAB code published with~\cite{zhu2024mimo}, run through a line-by-line Python port (validated in Appendix~\ref{app:setup}). The code uses $\lfloor N_{\mathrm{P}}/4\rfloor$ random probes, a $38$-point bandwidth grid $0.05{:}0.02{:}0.8$, and an identity prior on all $N_tN_r$ entries. In Stage~2 it pairs the $i$-th receive and transmit DPSS, so only $c$ of the $c^2$ retained Kronecker modes are covered deterministically, and the remaining pilot pairs are drawn with replacement.
  \item Known-$\mathcal{A}$ PSWF-CE (our implementation of the known-interval variant without covariance knowledge in~\cite{zhu2024mimo}): i.i.d.\ or stratified selection among the $\varepsilon$-retained DPSSs, identity prior on their span. Stratified selection, which we add, probes each retained 2D mode once before any repeats.
  \item $\varepsilon$-Oracle: stratified $\varepsilon$-retained pilots with the true covariance, corresponding to the variant with full statistical channel knowledge in~\cite{zhu2024mimo}.
  \item Genie reference: true covariance, pilots on its eigenvectors as in training design from known second-order statistics~\cite{kotecha2004transmit}, and our greedy power allocation. By Proposition~\ref{prop:greedy} this is the best allocation among pilots aligned with the true eigenmodes. Pilots outside that class, such as the $\varepsilon$-Oracle's, can do as well or better, so the genie is a reference, not a lower bound.
  \item Known-$W$ and blind AG-PSWF-CE (ours).
\end{itemize}
The published blind PSWF-CE is the reference estimator, since~\cite{zhu2024mimo} reports that it outperforms MMSE and compressed-sensing estimators, and Section~\ref{sec:sbl} adds a sparse Bayesian learning (SBL) baseline~\cite{tipping2001sparse,wipf2004sparse}. In the tables, bold marks the best estimator that does not know the covariance (genie, $\varepsilon$-Oracle, full-covariance oracle and perfect CSI excluded) and underline the best blind estimator; in Tables~\ref{tab:bw} and~\ref{tab:sched} bold marks the best design or rule in each row (bias by magnitude), and in Table~\ref{tab:rt} the fastest estimator.

\subsection{Main Comparison: NMSE versus SNR and Pilot Budget}
\label{sec:main}
\begin{figure*}[t]
  \centering
  \includegraphics[width=0.85\linewidth]{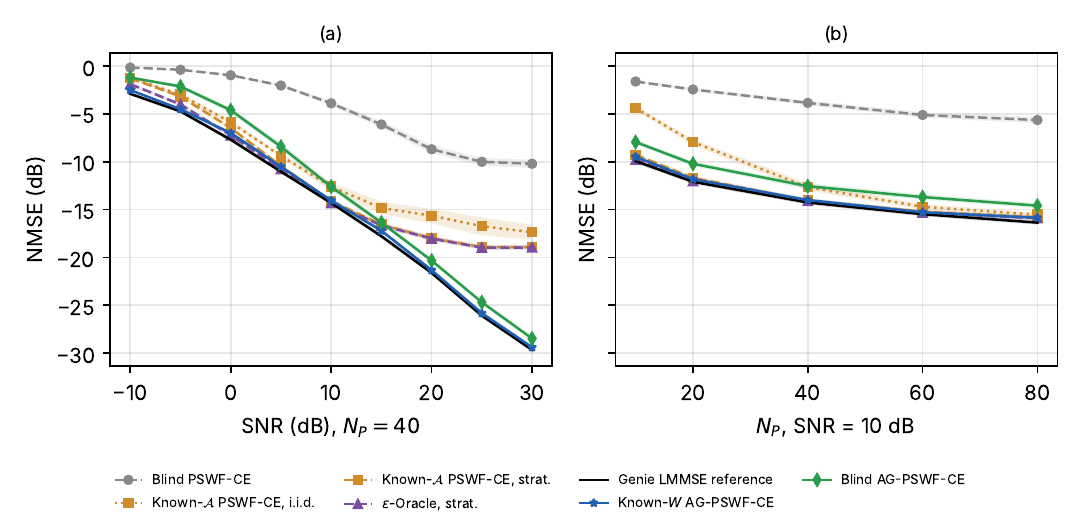}
  \caption{NMSE on $12\times12$ ULAs: (a) versus SNR, $N_{\mathrm{P}}=40$; (b) versus $N_{\mathrm{P}}$ at $10$~dB. Shaded bands: $95\%$ bootstrap CIs of the mean NMSE ($500$ paired trials). Our SNR axis is $12.04$~dB above that of~\cite{zhu2024mimo}.}
  \label{fig:nmse}
\end{figure*}

\begin{table*}[t]
  \centering
  \caption{NMSE (dB) versus SNR (dB), $12\times12$, $N_{\mathrm{P}}=40$. Blind: $W$ unknown; Known-$\mathcal{A}$/Known-$W$: true support; $\varepsilon$-Oracle and genie: true covariance}
  \label{tab:snr}
  \footnotesize
  \begin{tabular}{@{}lccccccccc@{}}
    \toprule
    Estimator & $-10$ & $-5$ & $0$ & $5$ & $10$ & $15$ & $20$ & $25$ & $30$ \\
    \midrule
Blind PSWF-CE~\cite{zhu2024mimo} & $-0.16$ & $-0.39$ & $-0.97$ & $-2.04$ & $-3.90$ & $-6.11$ & $-8.70$ & $-10.01$ & $-10.21$ \\
Known-$\mathcal{A}$ PSWF-CE~\cite{zhu2024mimo}, i.i.d.\ sel. & $-1.23$ & $-3.00$ & $-5.89$ & $-9.40$ & $-12.61$ & $-14.84$ & $-15.64$ & $-16.73$ & $-17.37$ \\
Known-$\mathcal{A}$ PSWF-CE~\cite{zhu2024mimo}, strat.\ sel. & $-1.28$ & $-3.18$ & $-6.47$ & $-10.45$ & $\mathbf{-14.11}$ & $-16.57$ & $-18.00$ & $-18.93$ & $-18.91$ \\
$\varepsilon$-Oracle~\cite{zhu2024mimo} (true $\mathbf{C}_{\mathbf{h}}$), strat. & $-1.90$ & $-4.02$ & $-7.25$ & $-10.78$ & $-14.32$ & $-16.65$ & $-18.03$ & $-18.97$ & $-18.97$ \\
Genie LMMSE reference~\cite{kotecha2004transmit} & $-2.91$ & $-4.74$ & $-7.70$ & $-11.04$ & $-14.31$ & $-17.78$ & $-21.62$ & $-26.08$ & $-29.66$ \\
Blind AG-PSWF-CE & $\underline{-1.21}$ & $\underline{-2.14}$ & $\underline{-4.62}$ & $\underline{-8.43}$ & $\underline{-12.61}$ & $\underline{-16.36}$ & $\underline{-20.33}$ & $\underline{-24.69}$ & $\underline{-28.47}$ \\
Known-$W$ AG-PSWF-CE & $\mathbf{-2.51}$ & $\mathbf{-4.52}$ & $\mathbf{-7.00}$ & $\mathbf{-10.53}$ & $-14.06$ & $\mathbf{-17.21}$ & $\mathbf{-21.34}$ & $\mathbf{-25.83}$ & $\mathbf{-29.40}$ \\
    \bottomrule
  \end{tabular}
\end{table*}

\begin{table}[t]
  \centering
  \caption{NMSE (dB) versus $N_{\mathrm{P}}$ at $10$~dB}
  \label{tab:pilots}
  \footnotesize
  \setlength{\tabcolsep}{2.5pt}
  \resizebox{\columnwidth}{!}{\begin{tabular}{@{}lccccc@{}}
    \toprule
    Estimator & $10$ & $20$ & $40$ & $60$ & $80$ \\
    \midrule
Blind PSWF-CE~\cite{zhu2024mimo} & $-1.62$ & $-2.45$ & $-3.86$ & $-5.12$ & $-5.65$ \\
Known-$\mathcal{A}$ PSWF-CE~\cite{zhu2024mimo}, i.i.d.\ sel. & $-4.39$ & $-7.95$ & $-12.66$ & $-14.72$ & $-15.53$ \\
Known-$\mathcal{A}$ PSWF-CE~\cite{zhu2024mimo}, strat.\ sel. & $-9.30$ & $-11.68$ & $\mathbf{-14.07}$ & $-15.21$ & $-15.80$ \\
$\varepsilon$-Oracle~\cite{zhu2024mimo} (true $\mathbf{C}_{\mathbf{h}}$), strat. & $-9.78$ & $-12.04$ & $-14.10$ & $-15.32$ & $-15.90$ \\
Genie LMMSE reference~\cite{kotecha2004transmit} & $-9.94$ & $-12.10$ & $-14.26$ & $-15.48$ & $-16.36$ \\
Blind AG-PSWF-CE & $\underline{-7.95}$ & $\underline{-10.22}$ & $\underline{-12.56}$ & $\underline{-13.69}$ & $\underline{-14.59}$ \\
Known-$W$ AG-PSWF-CE & $\mathbf{-9.49}$ & $\mathbf{-11.82}$ & $-14.01$ & $\mathbf{-15.29}$ & $\mathbf{-15.86}$ \\
    \bottomrule
  \end{tabular}}
\end{table}

Tables~\ref{tab:snr} and~\ref{tab:pilots} and Fig.~\ref{fig:nmse} give the main comparison.

\emph{Blind estimation.} Blind AG-PSWF-CE beats blind PSWF-CE at every SNR and pilot budget. The paired gains are $1.04$~dB [$0.92$, $1.16$] at $-10$~dB, $3.65$~dB [$3.39$, $3.95$] at $0$~dB, $8.72$~dB [$8.34$, $9.07$] at $10$~dB, $11.63$~dB [$11.23$, $12.03$] at $20$~dB and $18.26$~dB [$17.83$, $18.64$] at $30$~dB, and $6.3$ to $8.9$~dB over the pilot budgets at $10$~dB. Blind PSWF-CE saturates near $-10$~dB above $25$~dB SNR, while AG-PSWF-CE keeps improving because it does not truncate. Knowing the support still helps up to moderate SNR: at $10$~dB blind AG-PSWF-CE ($-12.61$~dB) is $1.5$~dB behind the stratified known-$\mathcal{A}$ PSWF-CE ($-14.11$~dB) and Known-$W$ AG-PSWF-CE ($-14.06$~dB), and it passes the truncated estimators with known support from $20$~dB on.

\emph{Known bandwidth: the truncation floor.} With $W$ known, AG-PSWF-CE is $0.22$ to $0.70$~dB from the genie reference over the whole SNR range, and its advantage over the truncated estimators appears where the floor takes over. At $20$~dB AG-PSWF-CE reaches $-21.34$~dB, against $-18.00$~dB for the stratified known-$\mathcal{A}$ PSWF-CE and $-18.03$~dB for the $\varepsilon$-Oracle, a gain of $3.34$~dB [$3.19$, $3.51$]. At $30$~dB the truncated estimators stay near $-18.9$~dB, as predicted by the energy in the discarded modes (Section~\ref{sec:intro}), while AG-PSWF-CE reaches $-29.40$~dB, $0.26$~dB from the genie reference. The $\varepsilon$-Oracle saturates because its pilots never excite the transition modes, and knowing the true covariance cannot make up for that.

\emph{Known bandwidth, low to moderate SNR.} Up to $10$~dB the stratified known-$\mathcal{A}$ PSWF-CE and the $\varepsilon$-Oracle are as close to the genie reference as AG-PSWF-CE. The paired gain of AG-PSWF-CE over the stratified estimator is $0.53$~dB [$0.34$, $0.70$] at $0$~dB and $-0.05$~dB [$-0.18$, $0.07$] at $10$~dB, and the $\varepsilon$-Oracle is $0.25$~dB better than AG-PSWF-CE at both SNRs. At $10$~dB the $\varepsilon$-Oracle even matches the genie reference ($-14.32$ versus $-14.31$~dB, well inside the CI), which is possible because its pilots lie outside the class covered by Proposition~\ref{prop:greedy}. The rule by which the baseline selects its pilots matters at small budgets: at $N_{\mathrm{P}}=10$, i.i.d.\ selection gives $-4.39$~dB and stratified selection $-9.30$~dB, which is within $0.2$~dB of AG-PSWF-CE. A large low-budget advantage over the known-$\mathcal{A}$ baseline therefore exists only against i.i.d.\ selection; against stratified selection, the greedy schedule adds little at moderate SNR.

\subsection{Factorial Ablation}
\label{sec:ablation}
\begin{table*}[t]
  \centering
  \caption{Factorial ablation: NMSE gain (dB) [$95\%$ CI]}
  \label{tab:ablation}
  \footnotesize
  \setlength{\tabcolsep}{3pt}
  \begin{tabular}{@{}lccccc@{}}
    \toprule
    $N_{\mathrm{P}}$ / SNR (dB) & $10/10$ & $40/0$ & $40/10$ & $40/20$ & $80/20$ \\
    \midrule
PSWF-CE-like~\cite{zhu2024mimo} $\to$ proposed (all three) & $6.58$ {\scriptsize[6.35, 6.79]} & $3.97$ {\scriptsize[3.67, 4.23]} & $6.56$ {\scriptsize[6.15, 6.98]} & $6.45$ {\scriptsize[5.61, 7.23]} & $6.95$ {\scriptsize[6.51, 7.39]} \\
Stage 1: core vs random & $4.12$ {\scriptsize[3.91, 4.33]} & $2.26$ {\scriptsize[2.00, 2.51]} & $4.54$ {\scriptsize[4.17, 4.92]} & $2.09$ {\scriptsize[1.56, 2.70]} & $0.80$ {\scriptsize[0.56, 1.08]} \\
Stage 1: core vs stratified & $2.82$ {\scriptsize[2.59, 3.04]} & $1.31$ {\scriptsize[1.04, 1.58]} & $3.05$ {\scriptsize[2.63, 3.48]} & $3.44$ {\scriptsize[2.59, 4.25]} & $0.40$ {\scriptsize[0.17, 0.69]} \\
Prior: Slepian vs $\mathbf{I}_\varepsilon$ & $0.44$ {\scriptsize[0.33, 0.56]} & $1.57$ {\scriptsize[1.41, 1.72]} & $1.03$ {\scriptsize[0.80, 1.26]} & $4.15$ {\scriptsize[3.95, 4.35]} & $6.44$ {\scriptsize[6.14, 6.77]} \\
Stage 2: count greedy vs strat. & $1.44$ {\scriptsize[1.30, 1.59]} & $0.40$ {\scriptsize[0.30, 0.51]} & $0.71$ {\scriptsize[0.51, 0.92]} & $4.08$ {\scriptsize[3.88, 4.28]} & $6.27$ {\scriptsize[6.01, 6.55]} \\
Stage 2: exact-post.\ vs count greedy & $-0.02$ {\scriptsize[-0.04, 0.01]} & $0.00$ {\scriptsize[-0.06, 0.07]} & $-0.02$ {\scriptsize[-0.09, 0.06]} & $0.07$ {\scriptsize[0.00, 0.14]} & $-0.09$ {\scriptsize[-0.17, -0.01]} \\
Interaction prior $\times$ Stage 2 & $0.33$ {\scriptsize[0.16, 0.51]} & $0.44$ {\scriptsize[0.31, 0.57]} & $0.68$ {\scriptsize[0.46, 0.89]} & $4.06$ {\scriptsize[3.85, 4.27]} & $6.28$ {\scriptsize[6.02, 6.56]} \\
    \bottomrule
  \end{tabular}
\end{table*}

To attribute the gain to the three components, we cross three Stage-1 designs (random, stratified random DPSS pairs of $W_{\mathrm{ref}}$, core-to-boundary), two priors ($\mathbf{I}_\varepsilon$, Slepian) and four Stage-2 rules (i.i.d., stratified, count-initialized greedy schedule, written ``count greedy'' in Table~\ref{tab:ablation}, and exact-posterior scheduler), for $N_{\mathrm{P}}\in\{10,20,40,80\}$ and SNR $\in\{0,10,20\}$~dB. With the $\mathbf{I}_\varepsilon$ prior every greedy rule is restricted to the $\varepsilon$-retained modes, so no cell spends pilots on modes its prior discards. Table~\ref{tab:ablation} lists the matched contrasts ($12\times12$, $500$ paired trials per cell). Each entry is the NMSE improvement of the first option over the second, with the other two factors held at the proposed choice (core-to-boundary probes, Slepian prior, count-initialized greedy schedule). All cells use the same $N_{\mathrm{P},1}$, total $N_{\mathrm{P}}$, unit pilot energy, bandwidth likelihood and channel/noise realizations. ``PSWF-CE-like'' denotes random Stage~1, $\mathbf{I}_\varepsilon$ prior and stratified Stage~2; the interaction is (Slepian $-$ $\mathbf{I}_\varepsilon$ with greedy) $-$ (Slepian $-$ $\mathbf{I}_\varepsilon$ with stratified Stage~2); all $288$ cells and the main effects are in the code repository.

The source of the gain depends on the regime. At moderate SNR and small budgets the Stage-1 design dominates: replacing random probes by core-to-boundary probes gains $3.5$ to $4.5$~dB at $10$~dB, and replacing stratified random DPSS probes gains $1.0$ to $3.1$~dB. At high SNR and large budgets the prior and the schedule dominate ($4.2$ and $4.1$~dB at $N_{\mathrm{P}}=40$, $6.4$ and $6.3$~dB at $N_{\mathrm{P}}=80$). The two contributions are not independent.

The interaction between prior and schedule is small at low SNR or with few pilots ($0.3$ to $0.7$~dB in the first three columns of Table~\ref{tab:ablation}) and grows to $4.1$~dB at $N_{\mathrm{P}}=40$ and $6.3$~dB at $N_{\mathrm{P}}=80$ at $20$~dB SNR, almost as large as either effect. The Slepian prior preserves the transition modes that a threshold would discard, and the greedy schedule sends more pilots to these modes as their expected contribution increases. Without the greedy schedule the modes below the threshold are never probed in Stage~2; without the prior they are not estimated at all. At high SNR the gain therefore comes from the coordinated use of prior information and pilot allocation, not from either component alone.

Lowering the threshold of the identity prior is not a substitute. With $\varepsilon=0.01$ and known $W$, the identity prior gains $2.0$~dB at $20$~dB but loses $3.6$~dB at $0$~dB and $6.3$~dB with $10$ pilots, because the flat prior amplifies noise in the transition modes.

\subsection{Controls: Likelihood, Prior Scale and Adaptivity}
\label{sec:gain}
\begin{table}[t]
  \centering
  \caption{Controls on the nominal channels, NMSE (dB)}
  \label{tab:lik}
  \footnotesize
  \setlength{\tabcolsep}{3pt}
  \resizebox{\columnwidth}{!}{\begin{tabular}{@{}lcccc@{}}
    \toprule
    SNR (dB) & $0$ & $10$ & $20$ & $30$ \\
    \midrule
Blind PSWF-CE~\cite{zhu2024mimo} & $-0.97$ & $-3.90$ & $-8.70$ & $-10.21$ \\
Blind PSWF-CE~\cite{zhu2024mimo}, margin $\times1.25$ & $-0.75$ & $-3.39$ & $-9.01$ & $-12.69$ \\
Blind PSWF-CE~\cite{zhu2024mimo}, margin $\times1.5$ & $-0.90$ & $-3.76$ & $-8.62$ & $-10.37$ \\
Blind PSWF-CE~\cite{zhu2024mimo}, AG grid & $-1.07$ & $-4.01$ & $-8.67$ & $-11.55$ \\
Fixed $W_{\mathrm{ref}}=0.20$, no Stage~1 & $\mathbf{-6.88}$ & $\mathbf{-12.64}$ & $-19.52$ & $-27.72$ \\
Blind AG-PSWF-CE, energy-scaled likelihood & $-4.00$ & $-10.07$ & $-17.99$ & $-27.26$ \\
Blind AG-PSWF-CE, joint $(W,\eta)$ ML, $\kappa=1.1$ & $-4.22$ & $-11.73$ & $-19.32$ & $-27.94$ \\
Blind AG-PSWF-CE, grid of~\cite{zhu2024mimo} & $-3.47$ & $-12.47$ & $-20.31$ & $\mathbf{-28.47}$ \\
Blind AG-PSWF-CE (Algorithm~\ref{alg:ag}) & $-4.62$ & $-12.61$ & $\mathbf{-20.33}$ & $\mathbf{-28.47}$ \\
    \bottomrule
  \end{tabular}}
\end{table}

The ablation holds the bandwidth likelihood fixed, whereas the published code also differs from Algorithm~\ref{alg:ag} in the likelihood scaling (Section~\ref{sec:stage1}), the bandwidth grid and the number of Stage-1 probes. Table~\ref{tab:lik} isolates these differences on the $500$ paired trials of Table~\ref{tab:snr}, and two further controls ask whether the bandwidth estimate is needed at all.

\emph{Likelihood scaling.} Running Algorithm~\ref{alg:ag} with the energy-scaled likelihood of the code of~\cite{zhu2024mimo}, which needs the channel power, centres the bandwidth estimate on the true value (median $\hat W=0.14$ to $0.15$, against $0.18$ to $0.20$ with the unscaled $\mathbf{S}_W$) and makes the NMSE $0.6$, $2.5$, $2.3$ and $1.2$~dB worse at $0$, $10$, $20$ and $30$~dB. The upward bias of the unscaled likelihood thus works as a bandwidth margin, even though the estimate itself is less accurate. With the energy-scaled likelihood the gain over blind PSWF-CE is still $3.03$~dB [$2.68$, $3.38$], $6.17$~dB [$5.63$, $6.70$], $9.29$~dB [$8.51$, $10.06$] and $17.04$~dB [$16.29$, $17.68$]; these are the gains that do not depend on the likelihood scaling.

\emph{Margin and grid.} Neither a bandwidth margin nor the grid explains the gap to the published code. The largest effect of either on blind PSWF-CE is $2.5$~dB, from a margin factor of $1.25$ at $30$~dB, where the gap is $18.26$~dB (Table~\ref{tab:lik}). Appendix~\ref{app:controls} reports the individual controls, including a joint maximum likelihood (ML) estimate of $W$ and the per-entry channel power $\eta$ with a bandwidth margin $\kappa$.

\emph{Prior scale.} Correcting the scale of the Slepian prior (Section~\ref{sec:prior}) with the true power, an oracle, improves the known-$W$ estimator by $0.76$~dB [$0.60$, $0.92$] at $0$~dB and by at most $0.24$~dB at $10$ and $20$~dB. In the blind estimator the oracle scale helps only at $0$~dB ($0.89$~dB). A blind calibration, a method-of-moments power estimate from the Stage-1 energy, is $0.88$~dB worse than no rescaling at $0$~dB and neutral at higher SNR, so the scale stays fixed.

\emph{Fixed reference bandwidth.} A non-adaptive estimator that skips Stage~1 and spends all $40$ pilots greedily on the DPSSs of $W_{\mathrm{ref}}=0.20$ with prior $\mathbf{S}_{W_{\mathrm{ref}}}^{\mathrm{T}}\otimes\mathbf{S}_{W_{\mathrm{ref}}}$ (the fixed-$W_{\mathrm{ref}}$ estimator) is $2.26$~dB [$1.99$, $2.52$] better than Algorithm~\ref{alg:ag} at $0$~dB, ties it at $10$~dB ($-0.02$~dB [$-0.35$, $0.26$]) and is $0.8$~dB worse at $20$ and $30$~dB. When the true band lies near $W_{\mathrm{ref}}$, the bandwidth estimate therefore adds little, and at $0$~dB the Stage-1 probes cost more than they return.

\emph{Random bandwidth.} Adaptivity is tested by drawing $W$ for every trial uniformly from $\{0.05,0.075,\dots,0.25\}$ and scaling every channel to $\mathbb{E}\|\mathbf{H}\|_{\mathrm{F}}^2=9$, so that the effective SNR does not change with $W$ ($500$ paired trials per SNR). Besides the fixed-$W_{\mathrm{ref}}$ estimator, we use the strongest non-adaptive prior we could construct, the \emph{mixture prior}: the covariance $\mathbb{E}_W[\mathbf{S}_W^{\mathrm{T}}\otimes\mathbf{S}_W]$ over the test distribution of $W$, with each $\mathbf{S}_W$ rescaled to the true trace, pilots scheduled greedily on the eigenvectors of its average on each side, and a dense LMMSE. Against the mixture prior, blind AG-PSWF-CE loses $2.09$~dB [$1.84$, $2.35$] at $0$~dB, ties at $10$~dB ($0.11$~dB [$-0.24$, $0.43$]) and gains $1.47$~dB [$1.19$, $1.76$] at $20$~dB and $1.93$~dB [$1.58$, $2.27$] at $30$~dB; against the fixed-$W_{\mathrm{ref}}$ estimator the figures are $-1.63$, $0.20$, $1.84$ and $1.90$~dB. The gain is concentrated on narrow bands: at $20$~dB it is $1.9$ to $5.3$~dB for $W\le0.125$ and between $-0.4$ and $1.2$~dB for $W\ge0.15$ against the mixture prior, and at $10$~dB the bandwidth estimate loses up to $1.3$~dB for $W$ between $0.175$ and $0.225$. Blind PSWF-CE is $3.3$ to $18.3$~dB behind blind AG-PSWF-CE, and known-$W$ AG-PSWF-CE is $0.8$ to $2.3$~dB ahead of it. The joint $(W,\eta)$ estimate with $\kappa=1.1$, the best value of the nominal sweep (Appendix~\ref{app:controls}), is $0.2$ to $0.5$~dB worse than Algorithm~\ref{alg:ag} at $0$ to $20$~dB.

Together, these controls locate the gain. Most of the gain over the code of~\cite{zhu2024mimo} comes from the Slepian prior and from pilots that put their energy into the band, namely the core-to-boundary probes and the greedy schedule. The bandwidth estimate adds about $1.5$ to $2$~dB at high SNR when the bandwidth is unknown, and costs about $2$~dB at $0$~dB.

\subsection{Comparison with Sparse Bayesian Learning}
\label{sec:sbl}
\begin{table}[t]
  \centering
  \caption{NMSE (dB) of blind estimators and SBL}
  \label{tab:sbl}
  \footnotesize
  \resizebox{\columnwidth}{!}{\begin{tabular}{@{}lcccccc@{}}
    \toprule
    Estimator & $0/40$ & $10/40$ & $20/40$ & $10/10$ & $\Gamma{=}0.25$ & 2-cluster \\
    \midrule
Blind PSWF-CE~\cite{zhu2024mimo} & $-0.88$ & $-3.73$ & $-8.18$ & $-1.63$ & $-7.72$ & $-9.43$ \\
Random pilots + SBL~\cite{tipping2001sparse,wipf2004sparse} & $0.25$ & $-1.44$ & $-7.58$ & $-0.12$ & $-5.51$ & $-7.98$ \\
AG pilots + SBL~\cite{tipping2001sparse,wipf2004sparse} & $\mathbf{-4.42}$ & $-11.68$ & $-18.65$ & $-8.21$ & $-17.66$ & $-19.30$ \\
Blind AG-PSWF-CE & $-4.35$ & $\mathbf{-12.92}$ & $\mathbf{-20.43}$ & $\mathbf{-8.37}$ & $\mathbf{-19.29}$ & $\mathbf{-20.52}$ \\
    \bottomrule
  \end{tabular}}
\end{table}

SBL separates the contribution of the prior from that of the pilots. We use SBL with expectation-maximization~\cite{wipf2004sparse} on a $2\times$ oversampled 2D DFT dictionary ($576$ atoms), which needs neither $W$ nor $\mathbf{C}_{\mathbf{h}}$. Its settings (oversampling $2$, $10$ iterations) were chosen in its favour from $\{1,2\}\times\{10,30\}$ in a separate short run, and it uses the true noise variance. We pair SBL with two pilot sets: random unit-norm pilots, the usual compressed-sensing choice, and exactly the measurements of blind AG-PSWF-CE. The second pairing isolates the effect of the prior.

With random pilots SBL performs worse than blind PSWF-CE (Table~\ref{tab:sbl}, whose columns give SNR in dB and $N_{\mathrm{P}}$; the last two columns use $\Gamma=0.25$ and a two-cluster spectrum at $20$~dB). Random probes put most of their energy outside the channel band, the same weakness as the Stage~1 of~\cite{zhu2024mimo}. With the AG pilots SBL comes close: it matches blind AG-PSWF-CE at $0$~dB ($+0.07$~dB [$-0.08$, $0.23$]) and is only $0.16$~dB behind with $10$ pilots, but falls behind by $1.23$~dB [$1.06$, $1.42$] at $10$~dB and $1.78$~dB [$1.56$, $1.99$] at $20$~dB. The Slepian prior also keeps a lead when it is mismatched, by $1.6$~dB for $\Gamma=0.25$ and $1.2$~dB for the two-cluster spectrum. The pilot design thus accounts for most of the blind gain, and the Slepian prior adds a further $1.2$ to $1.8$~dB over a generic sparse prior at moderate and high SNR.

\subsection{Bandwidth Estimation}
\label{sec:bw}
\begin{table*}[t]
  \centering
  \caption{Stage-1 bandwidth estimation, $N_{\mathrm{P},1}=8$}
  \label{tab:bw}
  \footnotesize
  \setlength{\tabcolsep}{2.6pt}
  \begin{tabular}{@{}cc|cccc|cccc|cccc@{}}
    \toprule
    & & \multicolumn{4}{c|}{Random probes~\cite{zhu2024mimo}} & \multicolumn{4}{c|}{Stratified $W_{\mathrm{ref}}$-DPSS} & \multicolumn{4}{c}{Core-to-boundary} \\
    $W$ & SNR & RMSE & bias & bnd. & NMSE & RMSE & bias & bnd. & NMSE & RMSE & bias & bnd. & NMSE \\
    \midrule
$0.05$ & $10$ & $0.098$ & $+0.032$ & $46$ & $-3.61$ & $0.071$ & $+0.022$ & $33$ & $-5.67$ & $\mathbf{0.030}$ & $\mathbf{+0.010}$ & $\mathbf{12}$ & $\mathbf{-8.16}$ \\
$0.05$ & $20$ & $0.039$ & $+0.014$ & $15$ & $-10.27$ & $0.043$ & $+0.013$ & $15$ & $-11.63$ & $\mathbf{0.016}$ & $\mathbf{+0.010}$ & $\mathbf{1}$ & $\mathbf{-17.27}$ \\
$0.15$ & $10$ & $0.132$ & $+0.045$ & $15$ & $-6.41$ & $0.071$ & $\mathbf{+0.017}$ & $7$ & $-8.72$ & $\mathbf{0.053}$ & $+0.038$ & $\mathbf{0}$ & $\mathbf{-12.62}$ \\
$0.15$ & $20$ & $0.067$ & $+0.041$ & $\mathbf{0}$ & $-16.97$ & $0.045$ & $\mathbf{+0.022}$ & $1$ & $-15.54$ & $\mathbf{0.038}$ & $+0.031$ & $\mathbf{0}$ & $\mathbf{-20.27}$ \\
$0.25$ & $10$ & $0.128$ & $+0.021$ & $12$ & $-6.43$ & $\mathbf{0.057}$ & $\mathbf{+0.004}$ & $\mathbf{2}$ & $\mathbf{-9.56}$ & $0.105$ & $+0.053$ & $4$ & $-9.52$ \\
$0.25$ & $20$ & $0.072$ & $+0.045$ & $1$ & $-16.76$ & $\mathbf{0.024}$ & $\mathbf{+0.009}$ & $\mathbf{0}$ & $\mathbf{-18.21}$ & $0.087$ & $+0.041$ & $1$ & $-17.25$ \\
$\Gamma{=}0.25$ & $20$ & $0.092$ & $+0.048$ & $2$ & $-14.58$ & $0.053$ & $\mathbf{+0.022}$ & $2$ & $-14.04$ & $\mathbf{0.051}$ & $+0.038$ & $\mathbf{0}$ & $\mathbf{-19.64}$ \\
2-cluster & $20$ & $0.068$ & $+0.044$ & $\mathbf{0}$ & $-18.74$ & $0.049$ & $\mathbf{+0.017}$ & $2$ & $-14.53$ & $\mathbf{0.035}$ & $+0.026$ & $\mathbf{0}$ & $\mathbf{-20.66}$ \\
off-centre & $20$ & $0.167$ & $+0.141$ & $\mathbf{2}$ & $-3.74$ & $0.226$ & $+0.216$ & $3$ & $\mathbf{-6.65}$ & $\mathbf{0.160}$ & $\mathbf{+0.134}$ & $9$ & $-3.54$ \\
    \bottomrule
  \end{tabular}
\end{table*}

The core-to-boundary probes are designed to improve bandwidth inference, so we measure the bandwidth error directly, as root-mean-square error (RMSE) and bias (Table~\ref{tab:bw}; all $W_{\mathrm{ref}}\in\{0.10,0.20,0.40\}$ and SNRs $0$, $10$, $20$~dB are in the code repository). Three designs share the same Stage-1 budget ($N_{\mathrm{P},1}=8$ unit-norm probes, $N_{\mathrm{P}}=40$, $300$ paired trials), the same likelihood and an unbiased grid $\{0.010,0.015,\dots,0.490\}$ that contains each true $W$ strictly inside. The table gives the RMSE and bias of $\hat W-W$, the fraction of estimates on the grid boundary (\%), and the downstream NMSE (dB) of the full blind estimator (Slepian prior, greedy schedule). DPSS probes use $W_{\mathrm{ref}}=0.20$; the last three rows have $W=0.15$.

Against random probes under the same likelihood, core-to-boundary probes estimate the bandwidth better. At $10$~dB they reduce the RMSE by $69\%$ ($W=0.05$) and $60\%$ ($W=0.15$), remove most boundary hits, and improve the downstream NMSE by $4.6$ and $6.2$~dB. For $W=0.25$ the reference $W_{\mathrm{ref}}=0.20$ is too narrow and the gain in RMSE is small, but with $W_{\mathrm{ref}}=0.40$ the RMSE falls from $0.128$ to $0.052$ ($59\%$). Against stratified probes on the same $W_{\mathrm{ref}}$-DPSSs the bandwidth RMSE is also lower for $W\le0.15$ (e.g., $0.038$ versus $0.045$ at $W=0.15$, $20$~dB) and higher for $W=0.25$, while the downstream NMSE is $2.5$ to $5.6$~dB better for $W\le0.15$. The NMSE gap is much larger than the small RMSE differences would explain, so a large part of the gain comes from the measurements themselves: they fall on the strongest channel modes and are reused by the LMMSE. The core-to-boundary estimates also carry a small positive bias ($+0.01$ to $+0.05$), which errs on the side of a slightly too-wide prior. For $W=0.25$ and $W_{\mathrm{ref}}=0.20$ stratified probes are $1.0$~dB better at $20$~dB, which again argues for $W_{\mathrm{ref}}\ge W$. The Stage-1 budget is not critical: with $N_{\mathrm{P}}=40$, any budget from $6$ to $20$ probes gives the same NMSE within $0.6$~dB, while $4$ probes are too few for the bandwidth estimate ($5$~dB loss at $10$~dB).

For reference, the Stage~1 of the code of~\cite{zhu2024mimo} itself ($10$ random probes, energy-scaled likelihood, grid up to $0.8$) is unbiased in the median but heavy-tailed: for $W=0.15$ its RMSE is $0.219$ at $10$~dB and $0.083$ at $20$~dB, against $0.053$ and $0.038$ for the core-to-boundary probes. For $W=0.25$ it is $0.194$ and $0.091$ against $0.105$ and $0.087$. The grids and probe counts differ, so this is not a matched comparison.

The robustness case $W=0.05$ of Section~\ref{sec:robust} uses the published grid $[0.06,0.40]$, which does not contain the true value. With that grid, $54\%$ and $64\%$ of the core-to-boundary estimates sit on the lower boundary at $10$ and $20$~dB, and the NMSE is $2.9$ and $1.4$~dB better than with the unbiased grid, so the reported $W=0.05$ results benefit from the grid floor. Under strong covariance mismatch ($\Gamma=0.25$, two clusters) the core-to-boundary probes keep a low bandwidth error; for the off-centre support every design fails, because none of them estimates the centre.

\subsection{Scheduler Variants and Stage-1 Basis Mismatch}
\label{sec:sched}
\begin{table*}[t]
  \centering
  \caption{Blind NMSE (dB) of four Stage-2 rules}
  \label{tab:sched}
  \footnotesize
  \begin{tabular}{@{}cc|cccc|cccc@{}}
    \toprule
    & & \multicolumn{4}{c|}{$10$~dB} & \multicolumn{4}{c}{$20$~dB} \\
    $W$ & $W_{\mathrm{ref}}$ & strat. & count & zero-count & exact-post. & strat. & count & zero-count & exact-post. \\
    \midrule
$0.05$ & $0.20$ & $-7.92$ & $-10.83$ & $\mathbf{-10.88}$ & $-10.61$ & $-12.72$ & $\mathbf{-18.03}$ & $-17.82$ & $-17.98$ \\
$0.15$ & $0.10$ & $-12.43$ & $-12.69$ & $\mathbf{-12.86}$ & $-12.79$ & $-16.67$ & $\mathbf{-20.58}$ & $-20.36$ & $-20.55$ \\
$0.15$ & $0.20$ & $-11.82$ & $-12.30$ & $\mathbf{-12.35}$ & $-12.34$ & $-15.96$ & $-20.19$ & $-19.93$ & $\mathbf{-20.23}$ \\
$0.15$ & $0.40$ & $-11.81$ & $-12.24$ & $\mathbf{-12.39}$ & $-12.21$ & $-17.36$ & $-20.22$ & $-20.26$ & $\mathbf{-20.35}$ \\
$0.25$ & $0.10$ & $-8.99$ & $-8.84$ & $\mathbf{-9.62}$ & $-9.59$ & $-14.39$ & $-14.26$ & $-16.58$ & $\mathbf{-16.83}$ \\
$0.25$ & $0.20$ & $-10.04$ & $-10.29$ & $-10.43$ & $\mathbf{-10.52}$ & $-15.65$ & $-18.26$ & $-18.08$ & $\mathbf{-18.59}$ \\
$0.25$ & $0.40$ & $-10.36$ & $-10.71$ & $-10.62$ & $\mathbf{-10.80}$ & $-16.15$ & $\mathbf{-18.25}$ & $-18.03$ & $-18.23$ \\
    \bottomrule
  \end{tabular}
\end{table*}

The count initialization of Algorithm~\ref{alg:ag} matches Stage-1 index pairs, although the $W_{\mathrm{ref}}$-DPSSs are not the $\hat W$-DPSSs. To test this approximation we implemented an exact-posterior scheduler. It conditions the prior on the actual Stage-1 rows, $\mathbf{C}_{\mathrm{post}}=\mathbf{C}-\mathbf{C}\mathbf{B}_1^{\mathrm{H}}(\mathbf{B}_1\mathbf{C}\mathbf{B}_1^{\mathrm{H}}+\sigma_z^2\mathbf{I})^{-1}\mathbf{B}_1\mathbf{C}$, and then picks, from the rank-one DPSS codebook of $\hat W$, the row $\mathbf{b}$ that maximizes $P_{\mathrm{T}}\mathbf{b}\mathbf{C}_{\mathrm{post}}^2\mathbf{b}^{\mathrm{H}}/(\sigma_z^2+P_{\mathrm{T}}\mathbf{b}\mathbf{C}_{\mathrm{post}}\mathbf{b}^{\mathrm{H}})$, updating $\mathbf{C}_{\mathrm{post}}$ after each choice. The rule is greedy within the codebook and is not an optimal experimental design. Table~\ref{tab:sched} compares it ($N_{\mathrm{P}}=40$, $200$ paired trials on identical Stage-1 data) with the count-initialized greedy schedule (``count''), a zero-count variant and stratified selection for $W\in\{0.05,0.15,0.25\}$ and $W_{\mathrm{ref}}\in\{0.10,0.20,0.40\}$.

In the nominal model the exact-posterior scheduler changes the NMSE by less than $0.1$~dB in every factorial cell (Table~\ref{tab:ablation}) and lowers the posterior trace only slightly. The count initialization fails in one situation: when $W_{\mathrm{ref}}$ is well below the true band ($W=0.25$, $W_{\mathrm{ref}}=0.10$), it credits modes that Stage~1 did not really measure. There the zero-count and the exact-posterior rules gain $2.3$ and $2.6$~dB at $20$~dB SNR. Choosing $W_{\mathrm{ref}}$ at or above the expected bandwidth avoids the problem at no cost; the exact-posterior rule removes it but takes $9.5$~ms instead of $1.3$~ms per estimate at $12\times12$ and $0.74$~s instead of $3.6$~ms at $24\times24$ (Section~\ref{sec:rate}).

\subsection{Robustness}
\label{sec:robust}
\begin{figure*}[t]
  \centering
  \includegraphics[width=0.85\linewidth]{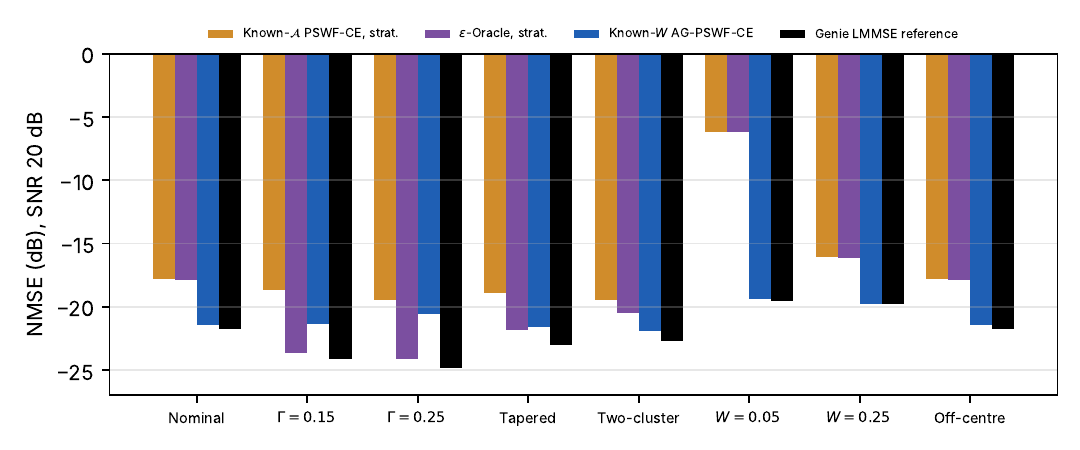}
  \caption{NMSE at $20$~dB SNR, $N_{\mathrm{P}}=40$, $12\times12$, when one parameter of the nominal model is changed ($300$ paired trials). ``Off-centre'' shifts the support to $[0.15,0.45]$; the known-interval estimators use modulated DPSSs.}
  \label{fig:robust}
\end{figure*}

Fig.~\ref{fig:robust} changes one parameter of the nominal model at a time at $20$~dB SNR.

\emph{Correlated wavenumber components and non-flat spectra.} A larger $\Gamma$ ($0.15$ or $0.25$) makes the channel non-stationary across the array (Section~\ref{sec:system}), and the Slepian prior becomes a poor stand-in for the covariance. The $\varepsilon$-Oracle, which knows the true covariance, then beats Known-$W$ AG-PSWF-CE by $2.3$ and $3.5$~dB, and AG-PSWF-CE ends up $2.8$ and $4.3$~dB from the genie reference. For a cosine-tapered spectrum, AG-PSWF-CE and the $\varepsilon$-Oracle are within $0.2$~dB of each other; for a two-cluster spectrum, AG-PSWF-CE is $1.5$~dB better.

\emph{Bandwidth.} For a narrow support ($W=0.05$) the threshold keeps a single DPSS, and every $\varepsilon$-truncated estimator saturates near $-6.2$~dB. AG-PSWF-CE reaches $-19.4$~dB ($13.2$~dB better), within $0.2$~dB of the genie reference, and the blind version reaches $-18.2$~dB. The blind bandwidth grid starts at $0.06$, so here $\hat W$ cannot reach the true $W=0.05$; extending the grid to $[0.03,0.40]$ makes the blind estimate $1.6$~dB worse at $10$~dB and $0.2$~dB worse at $20$~dB. At $0$~dB every blind variant has an NMSE above $0$~dB for this narrow band (in the setting of Table~\ref{tab:sched}), i.e., it is worse than the zero estimate. For a wide support ($W=0.25$) the gain over the truncated baselines is $3.7$~dB.

\emph{Off-centre support.} Both blind estimators assume a centred support and fail for $\mathcal{A}=[0.15,0.45]$ ($-3.7$ and $-2.7$~dB at $20$~dB). The known-interval variants are not affected. Section~\ref{sec:ext} adds a detection step for this case.

\emph{Reference bandwidth.} Moving $W_{\mathrm{ref}}$ between $0.10$ and $0.40$ changes the blind NMSE at $10$~dB by at most $0.7$~dB for $W\in\{0.05,0.15\}$. For $W=0.25$, choosing $W_{\mathrm{ref}}=0.10$ costs $2.4$~dB against the best $W_{\mathrm{ref}}$ of this sweep ($0.30$), and $1.5$ to $1.9$~dB against $W_{\mathrm{ref}}\in\{0.20,0.40\}$ in Table~\ref{tab:sched}, so $W_{\mathrm{ref}}$ should not be set below the expected bandwidth.

\emph{At $10$~dB SNR} (data in the code repository) the differences are smaller. AG-PSWF-CE is within $0.7$~dB of the stratified known-$\mathcal{A}$ PSWF-CE in every case except the narrow band, where it still gains $6.6$~dB, and the $\varepsilon$-Oracle is ahead by up to $2.5$~dB ($\Gamma=0.25$).

\emph{Independent channel model.} All tests above draw channels from~\eqref{eq:wavenumber_corr}. We also use a geometric ray-cluster model that is generated differently (it is not an implementation of the 3GPP CDL models). It has far-field $\lambda_c/2$ ULAs, three clusters per realization with transmit and receive centres drawn uniformly in $[-0.15,0.15]$, $20$ rays per cluster with Laplacian offsets of scale $\sigma_u\in\{0.01,0.04\}$ clipped to the support, exponential cluster powers, and the same mean channel energy. Its channels are not Kronecker separable, although its average covariance is still within $1.9\%$ ($\sigma_u=0.01$) and $9.2\%$ ($\sigma_u=0.04$) of the best scaled $\mathbf{S}_W^{\mathrm{T}}\otimes\mathbf{S}_W$. Over $300$ paired trials the conclusions carry over. Blind AG-PSWF-CE gains $3.3$ to $3.5$~dB over blind PSWF-CE at $0$~dB, $8.0$ to $8.1$~dB at $10$~dB and $11.6$ to $11.8$~dB at $20$~dB. Known-$W$ AG-PSWF-CE is within $0.6$~dB of an LMMSE that uses the true non-separable covariance with the same pilots, ties the stratified known-$\mathcal{A}$ PSWF-CE at $10$~dB ($+0.15$ and $-0.24$~dB) and gains $2.8$ and $3.9$~dB at $20$~dB. On these sparser channels SBL on the AG pilots is $0.3$ to $0.7$~dB better than the Slepian LMMSE at $0$~dB, but $1.1$ to $1.9$~dB worse at $20$~dB.

\begin{table}[t]
  \centering
  \caption{NMSE (dB) under skewed covariance mismatch}
  \label{tab:mis}
  \footnotesize
  \resizebox{\columnwidth}{!}{\begin{tabular}{@{}lcccccc@{}}
    \toprule
    Mismatch & \multicolumn{2}{c}{$20\%$} & \multicolumn{2}{c}{$44\%$} & \multicolumn{2}{c}{$60\%$} \\
    SNR (dB) & $10$ & $20$ & $10$ & $20$ & $10$ & $20$ \\
    \midrule
Blind PSWF-CE~\cite{zhu2024mimo} & $-3.54$ & $-7.52$ & $-3.38$ & $-7.25$ & $-3.56$ & $-7.11$ \\
Known-$\mathcal{A}$ PSWF-CE~\cite{zhu2024mimo}, strat. & $-12.58$ & $-17.08$ & $-11.94$ & $-17.18$ & $-12.53$ & $-17.01$ \\
Known-$W$ AG-PSWF-CE & $\mathbf{-13.01}$ & $\mathbf{-19.39}$ & $\mathbf{-12.31}$ & $\mathbf{-19.90}$ & $\mathbf{-12.67}$ & $\mathbf{-19.87}$ \\
Blind AG-PSWF-CE & $\underline{-11.48}$ & $\underline{-19.03}$ & $\underline{-11.48}$ & $\underline{-19.35}$ & $\underline{-11.73}$ & $\underline{-19.11}$ \\
AG pilots + SBL~\cite{tipping2001sparse,wipf2004sparse} & $-11.43$ & $-17.35$ & $-11.47$ & $-17.58$ & $-11.80$ & $-17.38$ \\
Full-cov.\ oracle (AG pilots) & $-13.19$ & $-19.59$ & $-13.20$ & $-20.80$ & $-14.18$ & $-21.36$ \\
    \bottomrule
  \end{tabular}}
\end{table}

\emph{Larger covariance mismatch.} To depart further from the Slepian structure, we draw the ray-cluster centres from a sub-range of the support ($[-0.12,0.15]$, $[-0.08,0.15]$, $[-0.05,0.15]$). This skews the average angular spectrum and gives a relative covariance mismatch of $20\%$, $44\%$ and $60\%$ to the best scaled $\mathbf{S}_W^{\mathrm{T}}\otimes\mathbf{S}_W$ (Table~\ref{tab:mis}). As the mismatch grows, the gap between Known-$W$ AG-PSWF-CE and an LMMSE with the true covariance and the same pilots grows from $0.2$ to $1.5$~dB at both $10$ and $20$~dB. Since that LMMSE uses the AG pilots, the gap is a lower bound on the loss to an estimator that also designs its pilots for the true covariance. AG-PSWF-CE still beats the stratified known-$\mathcal{A}$ PSWF-CE by $2.3$ to $2.9$~dB at $20$~dB but by only $0.1$ to $0.4$~dB at $10$~dB, and blind AG-PSWF-CE keeps a gain of $7.9$ to $12.1$~dB over blind PSWF-CE at $10$ and $20$~dB. At $0$~dB, SBL on the AG pilots is $0.7$~dB better than the Slepian LMMSE in every mismatch case.

\subsection{Sensitivity to the Assumed SNR}
\label{sec:snrerr}
\begin{table}[t]
  \centering
  \caption{NMSE (dB) with assumed SNR offset $\delta$ (dB)}
  \label{tab:snrerr}
  \footnotesize
  \resizebox{\columnwidth}{!}{\begin{tabular}{@{}llccccc@{}}
    \toprule
    SNR & Estimator & $\delta=-6$ & $-3$ & $0$ & $+3$ & $+6$ \\
    \midrule
\multirow{4}{*}{$0$} & Blind PSWF-CE~\cite{zhu2024mimo} & $-0.47$ & $-0.73$ & $-0.95$ & $-1.12$ & $\underline{-0.78}$ \\
 & Blind AG-PSWF-CE & $\underline{-1.62}$ & $\underline{-3.54}$ & $\underline{-4.71}$ & $\underline{-1.86}$ & $0.90$ \\
 & Known-$\mathcal{A}$ PSWF-CE~\cite{zhu2024mimo}, strat. & $\mathbf{-5.10}$ & $\mathbf{-6.25}$ & $-6.36$ & $-6.21$ & $-5.80$ \\
 & Known-$W$ AG-PSWF-CE & $-4.92$ & $-5.88$ & $\mathbf{-6.87}$ & $\mathbf{-7.65}$ & $\mathbf{-7.42}$ \\
\midrule
\multirow{4}{*}{$10$} & Blind PSWF-CE~\cite{zhu2024mimo} & $-2.15$ & $-3.31$ & $-4.05$ & $-3.57$ & $-2.41$ \\
 & Blind AG-PSWF-CE & $\underline{-9.94}$ & $\underline{-11.94}$ & $\underline{-12.52}$ & $\underline{-11.59}$ & $\underline{-10.17}$ \\
 & Known-$\mathcal{A}$ PSWF-CE~\cite{zhu2024mimo}, strat. & $\mathbf{-13.92}$ & $\mathbf{-14.23}$ & $\mathbf{-14.17}$ & $-14.21$ & $-14.19$ \\
 & Known-$W$ AG-PSWF-CE & $-11.32$ & $-13.20$ & $-14.11$ & $\mathbf{-14.43}$ & $\mathbf{-14.21}$ \\
\midrule
\multirow{4}{*}{$20$} & Blind PSWF-CE~\cite{zhu2024mimo} & $-5.72$ & $-7.01$ & $-8.89$ & $-8.53$ & $-7.72$ \\
 & Blind AG-PSWF-CE & $\underline{-18.17}$ & $\underline{-19.35}$ & $\underline{-20.18}$ & $\underline{-19.95}$ & $\underline{-19.22}$ \\
 & Known-$\mathcal{A}$ PSWF-CE~\cite{zhu2024mimo}, strat. & $-18.06$ & $-18.07$ & $-18.07$ & $-18.07$ & $-18.07$ \\
 & Known-$W$ AG-PSWF-CE & $\mathbf{-18.30}$ & $\mathbf{-20.10}$ & $\mathbf{-21.32}$ & $\mathbf{-21.61}$ & $\mathbf{-21.46}$ \\
    \bottomrule
  \end{tabular}}
\end{table}

Table~\ref{tab:snrerr} uses an assumed SNR that is off by $-6$ to $+6$~dB in the schedule, the bandwidth likelihood and the LMMSE, while the noise keeps its true variance. Underestimating the SNR by $6$~dB costs Known-$W$ AG-PSWF-CE $2.0$ to $3.0$~dB and the blind version $2.0$ to $3.1$~dB. Overestimating it slightly helps the known-$W$ estimator (by $0.1$ to $0.8$~dB), consistent with the under-scaling of the prior noted in Section~\ref{sec:prior} ($4.4$~dB in total channel power). The blind estimator is most sensitive at $0$~dB, where a $6$~dB overestimate costs $5.6$~dB; blind PSWF-CE, whose estimate is poor at this SNR anyway, changes by less than $0.5$~dB over all $\delta$ at this SNR. The stratified known-$\mathcal{A}$ PSWF-CE, with its identity prior, changes by at most $1.3$~dB. Blind AG-PSWF-CE stays ahead of blind PSWF-CE in $14$ of the $15$ cells; the exception is $0$~dB with a $6$~dB overestimate.

\subsection{Asymmetric Arrays, Unknown Noise and Off-Centre Supports}
\label{sec:ext}
\emph{Asymmetric supports and arrays.} Algorithm~\ref{alg:ag} ties $W_t=W_r$. Estimating them separately on a $35\times35$ grid, with $\gamma_{ab}=\tilde\lambda_{t,a}\tilde\lambda_{r,b}$ from the two bases, pays off when the supports differ strongly: for $12\times12$ arrays with $(W_r,W_t)=(0.05,0.25)$ it gains $1.88$~dB [$1.46$, $2.33$] at $10$~dB, $4.62$~dB [$3.44$, $5.93$] at $20$~dB and $6.0$~dB at $30$~dB over the tied estimate, and $2.0$ to $7.0$~dB for $(0.25,0.05)$ at $10$ to $30$~dB. For $(0.10,0.20)$ the two variants tie within $0.8$~dB, and for $16\times8$ arrays the separate estimate for each side loses $1.3$ to $3.1$~dB with equal supports and $1.0$ to $4.5$~dB with $(W_r,W_t)=(0.20,0.10)$ at $10$ to $30$~dB, because it spends the same Stage-1 data on two parameters. Both variants beat the port of the code of~\cite{zhu2024mimo}, which uses one $W$ for both sides, in every case (by $1.6$ to $16.1$~dB; $300$ paired trials per point). For $N_t\neq N_r$ the published code is not defined, and the port draws the transmit DPSSs from the transmit basis.

\emph{Unknown noise variance.} We replace the known $\sigma_z^2$ by two estimates on the nominal channels ($500$ paired trials). In the first, Stage~1 maximizes the likelihood~\eqref{eq:map_bw} jointly over $W$ and $\sigma_z^2$, and ten expectation-maximization steps refine $\sigma_z^2$ for the LMMSE; it costs $0.74$, $1.26$ and $0.53$~dB at $10$, $20$ and $30$~dB and gains $0.68$~dB at $0$~dB, where the estimate compensates for the under-scaled prior. In the second, $4$ of the $40$ slots are silent and give $\hat\sigma_z^2$ directly; it costs $1.69$~dB at $0$~dB and $0.57$ to $0.96$~dB at higher SNR. The assumption of a known SNR is therefore worth about $1$~dB.

\emph{Off-centre supports.} A detect-then-adapt rule handles shifted supports without a cost on centred channels. After the centred Stage~1, it compares the centred likelihood with a likelihood over centre and bandwidth on the same probes, and only if the centred model loses by more than $\tau=6$ (log-likelihood) spends $4$ extra probes modulated to the estimated centre. On centred channels it never triggered in $1200$ trials ($300$ per SNR from $0$ to $30$~dB), so its cost there is zero. For $\mathcal{A}=[0.15,0.45]$ it detects the shift in $41\%$, $99.7\%$ and $100\%$ of the trials at $10$, $20$ and $30$~dB, and gains $10.07$~dB [$8.84$, $11.30$] and $16.2$~dB over Algorithm~\ref{alg:ag} at $20$ and $30$~dB, but remains $7.7$~dB behind the known-interval estimator at $20$~dB. For $\mathcal{A}=[-0.65,-0.35]$ the centred probes see too little energy: it gains only $1.0$ and $5.5$~dB at $20$ and $30$~dB, and nothing at lower SNR.

\subsection{3GPP CDL Channels}
\label{sec:cdl}
\begin{table}[t]
  \centering
  \caption{NMSE (dB) on 3GPP CDL channels~\cite{3gpp38901}, $12\times12$, $N_{\mathrm{P}}=40$}
  \label{tab:cdl}
  \footnotesize
  \setlength{\tabcolsep}{3pt}
  \resizebox{\columnwidth}{!}{\begin{tabular}{@{}lcccccc@{}}
    \toprule
    & \multicolumn{3}{c}{$10$~dB} & \multicolumn{3}{c}{$20$~dB} \\
    Profile & PSWF-CE~\cite{zhu2024mimo} & AG & Genie~\cite{kotecha2004transmit} & PSWF-CE~\cite{zhu2024mimo} & AG & Genie~\cite{kotecha2004transmit} \\
    \midrule
CDL-A & $\mathbf{-0.48}$ & $-0.21$ & $-3.84$ & $\mathbf{-1.18}$ & $-0.70$ & $-6.39$ \\
CDL-B & $\mathbf{-0.52}$ & $-0.40$ & $-1.13$ & $\mathbf{-1.17}$ & $-1.03$ & $-2.05$ \\
CDL-C & $-0.52$ & $\mathbf{-0.73}$ & $-4.00$ & $\mathbf{-1.06}$ & $-1.02$ & $-6.87$ \\
CDL-D (LOS) & $-6.59$ & $\mathbf{-9.67}$ & $-9.88$ & $-9.23$ & $\mathbf{-11.03}$ & $-14.08$ \\
CDL-E (LOS) & $-6.48$ & $\mathbf{-8.70}$ & $-9.62$ & $-8.44$ & $\mathbf{-9.41}$ & $-12.50$ \\
CDL-C, $10^\circ$ & $-2.41$ & $\mathbf{-5.67}$ & $-8.41$ & $-4.62$ & $\mathbf{-8.12}$ & $-14.81$ \\
CDL-C, $25^\circ$ & $-1.07$ & $\mathbf{-1.88}$ & $-4.32$ & $-2.05$ & $\mathbf{-3.47}$ & $-6.53$ \\
    \bottomrule
  \end{tabular}}
\end{table}

We generate TR~38.901~\cite{3gpp38901} CDL channels with the MATLAB function \texttt{nrCDLChannel}: $12\times12$ $\lambda_c/2$ ULAs with isotropic elements, $f_c=3.5$~GHz, $100$~ns delay spread, one narrowband snapshot per seed ($300$ seeds), scaled to $\mathbb{E}\|\mathbf{H}\|_{\mathrm{F}}^2=9$. Besides the five standard profiles we use CDL-C with angle scaling to $10^\circ$ and $25^\circ$ azimuth spreads around broadside. The genie reference uses the eigenvectors of the sample covariance on each side as pilots and the full sample covariance in the LMMSE; the covariance is estimated from $300$ further channels generated with other seeds, so the genie never sees the evaluation channels.

Table~\ref{tab:cdl} shows that the outcome depends on the angular spread. For the line-of-sight (LOS) profiles CDL-D and E and for CDL-C with $10^\circ$ spreads, blind AG-PSWF-CE gains $1.0$ to $3.8$~dB and $2.0$ to $4.3$~dB over blind PSWF-CE at $0$ to $30$~dB. It stays $0.2$ to $12.1$~dB behind the genie reference because the cluster spectrum is far from flat. With $25^\circ$ spreads the gain is $0.1$ to $1.8$~dB. The non-line-of-sight (NLOS) profiles CDL-A, B and C spread their power over most of the spatial band (the $90\%$-power width is $0.6$ to $0.9$ in digital frequency, and the receive-side centre is up to $0.4$ away from zero), and with $40$ pilots no estimator does well. Blind AG-PSWF-CE and blind PSWF-CE stay within $0.5$~dB of each other, between $0.1$ and $-1.4$~dB. The baseline is slightly better on CDL-A at every SNR ($0.2$ to $0.5$~dB) and on CDL-B and C at $20$~dB (by at most $0.14$~dB). The fixed-$W_{\mathrm{ref}}=0.20$ estimator is within $0.9$~dB of blind AG-PSWF-CE on every CDL profile, so on these channels the bandwidth estimate brings no measurable benefit.

The effectiveness of AG-PSWF-CE thus depends strongly on the angular characteristics of the channel. The improvement is consistent for LOS and narrow-spread conditions, where the dominant energy occupies a compact region of the spatial-frequency domain. For wide-spread NLOS profiles the energy extends over a much broader range, the Slepian eigenvalues no longer reflect the actual mode powers, and the performance is close to that of the baseline or slightly worse. AG-PSWF-CE is suited to spatially concentrated propagation and is not uniformly better across the 3GPP profiles.

\subsection{Rate and Runtime}
\label{sec:rate}
\begin{table}[t]
  \centering
  \caption{Rate (bit/s/Hz) with estimated CSI}
  \label{tab:rate}
  \footnotesize
  \setlength{\tabcolsep}{3pt}
  \resizebox{\columnwidth}{!}{\begin{tabular}{@{}lccc|ccc@{}}
    \toprule
    & \multicolumn{3}{c|}{Ideal receiver} & \multicolumn{3}{c}{Mismatched receiver} \\
    SNR (dB) & $0$ & $10$ & $20$ & $0$ & $10$ & $20$ \\
    \midrule
Blind PSWF-CE~\cite{zhu2024mimo} & $2.09$ & $6.92$ & $14.08$ & $1.52$ & $5.82$ & $11.76$ \\
Known-$\mathcal{A}$ PSWF-CE~\cite{zhu2024mimo}, strat. & $2.86$ & $\mathbf{7.88}$ & $15.15$ & $2.68$ & $7.55$ & $\mathbf{14.60}$ \\
Known-$W$ AG-PSWF-CE & $\mathbf{2.88}$ & $7.87$ & $\mathbf{15.22}$ & $\mathbf{2.77}$ & $\mathbf{7.58}$ & $14.56$ \\
Blind AG-PSWF-CE & $\underline{2.76}$ & $\underline{7.83}$ & $\underline{15.21}$ & $\underline{2.53}$ & $\underline{7.44}$ & $\underline{14.46}$ \\
Genie LMMSE reference~\cite{kotecha2004transmit} & $2.92$ & $7.88$ & $15.23$ & $2.81$ & $7.56$ & $14.53$ \\
Perfect CSI & $3.04$ & $7.95$ & $15.28$ & $3.04$ & $7.95$ & $15.28$ \\
    \bottomrule
  \end{tabular}}
\end{table}

NMSE does not translate one-to-one into rate, and the rate depends on how the receiver uses the estimate. In both receiver models the transmitter applies eigen-beamforming and water-filling designed on $\hat{\mathbf{H}}$ with total power $P_{\mathrm{T}}$. The \emph{ideal receiver} knows the resulting effective channel and applies MMSE reception with successive interference cancellation, with rate $\log_2\det(\mathbf{I}+\rho\mathbf{H}\mathbf{Q}\mathbf{H}^{\mathrm{H}})$. The \emph{mismatched receiver} builds per-stream linear MMSE filters from $\hat{\mathbf{H}}$ alone, with rate $\sum_k\log_2(1+\mathrm{SINR}_k)$, where the SINRs are evaluated on the true channel and interference is treated as noise. We use both rates to rank the estimators. Table~\ref{tab:rate} ($300$ paired trials) gives the rates before the pilot-overhead factor $(1-N_{\mathrm{P}}/T_{\mathrm{c}})$, which all CSI-based entries share; for $T_{\mathrm{c}}=100$, $200$, $500$ and $1000$ symbols it scales them by $0.60$, $0.80$, $0.92$ and $0.96$ (full sweep in the code repository).

For the ideal receiver, blind AG-PSWF-CE improves the rate of blind PSWF-CE by $0.67$ [$0.59$, $0.75$], $0.92$ [$0.81$, $1.03$] and $1.12$ [$1.00$, $1.25$]~bit/s/Hz at $0$, $10$ and $20$~dB. The mismatched receiver is more sensitive to estimation errors, and there the gains grow to $1.01$ [$0.91$, $1.12$], $1.62$ [$1.45$, $1.79$] and $2.70$ [$2.42$, $3.00$]~bit/s/Hz. When the support is known, the rates are practically equal: Known-$W$ AG-PSWF-CE and the stratified known-$\mathcal{A}$ PSWF-CE differ by at most $0.09$~bit/s/Hz, and at $20$~dB the stratified estimator is slightly better with the mismatched receiver ($0.05$~bit/s/Hz). The rate benefit is therefore a property of the blind setting. NMSE and rate can also rank estimators differently: with the mismatched receiver at $20$~dB the genie reference has the lowest NMSE but a lower rate ($14.53$) than the stratified known-$\mathcal{A}$ PSWF-CE ($14.60$).

\begin{table}[t]
  \centering
  \caption{Runtime per estimate (ms), median [interquartile range]}
  \label{tab:rt}
  \footnotesize
  \setlength{\tabcolsep}{3pt}
  \resizebox{\columnwidth}{!}{\begin{tabular}{@{}lccc@{}}
    \toprule
    Estimator & $12\times12$, $N_{\mathrm{P}}=40$ & $24\times24$, $N_{\mathrm{P}}=120$ & $32\times32$, $N_{\mathrm{P}}=200$ \\
    \midrule
Blind PSWF-CE~\cite{zhu2024mimo} & $3.5$ {\scriptsize[3.4, 3.6]} & $7.1$ {\scriptsize[7.0, 7.1]} & $12.3$ {\scriptsize[12.0, 12.8]} \\
Known-$W$ AG-PSWF-CE & $\mathbf{0.5}$ {\scriptsize[0.5, 0.5]} & $\mathbf{2.3}$ {\scriptsize[2.2, 2.3]} & $\mathbf{5.0}$ {\scriptsize[4.9, 5.0]} \\
Blind AG-PSWF-CE & $1.3$ {\scriptsize[1.3, 1.4]} & $3.6$ {\scriptsize[3.5, 3.7]} & $6.8$ {\scriptsize[6.8, 6.9]} \\
Blind AG, exact-post.\ scheduler & $9.5$ {\scriptsize[9.5, 9.6]} & $738$ {\scriptsize[735, 749]} & n/a \\
    \bottomrule
  \end{tabular}}
\end{table}

Table~\ref{tab:rt} gives runtimes of our unoptimized Python implementation (Python~3.13, NumPy~2.5 with OpenBLAS~0.3.34, one BLAS thread, Intel Xeon $2.3$~GHz, Linux; warm-up run excluded; $50$, $30$ and $20$ estimates for $12^2$, $24^2$ and $32^2$, and $30$ and $10$ for the exact-posterior scheduler); only the ratios are meaningful. For a like-for-like comparison, the port of blind PSWF-CE is timed with the same $N_{\mathrm{P}}\times N_{\mathrm{P}}$ solver identities as our estimator (it returns the same estimate as the exact port). Blind AG-PSWF-CE then needs $39\%$, $51\%$ and $56\%$ of the runtime of blind PSWF-CE at $12\times12$, $24\times24$ and $32\times32$, so its accuracy gain comes with a lower cost. The exact-posterior scheduler costs about $7$ times more than the count-initialized greedy schedule at $12\times12$ and over $200$ times more at $24\times24$, and it was not run at $32\times32$.

\subsection{Larger Arrays}
\label{sec:arrays}
\begin{table}[t]
  \centering
  \caption{NMSE (dB), $24\times24$, $N_{\mathrm{P}}=120$}
  \label{tab:24}
  \footnotesize
  \setlength{\tabcolsep}{3pt}
  \resizebox{\columnwidth}{!}{\begin{tabular}{@{}lcccc@{}}
    \toprule
    Estimator & $0$~dB & $10$~dB & $20$~dB & $30$~dB \\
    \midrule
Blind PSWF-CE~\cite{zhu2024mimo} & $-0.73$ & $-4.61$ & $-11.78$ & $-14.46$ \\
Known-$\mathcal{A}$ PSWF-CE~\cite{zhu2024mimo}, i.i.d.\ sel. & $-6.58$ & $-13.92$ & $-18.21$ & $-19.66$ \\
Known-$\mathcal{A}$ PSWF-CE~\cite{zhu2024mimo}, strat.\ sel. & $-7.23$ & $-15.77$ & $-21.78$ & $-23.23$ \\
$\varepsilon$-Oracle~\cite{zhu2024mimo} (true $\mathbf{C}_{\mathbf{h}}$), strat. & $-8.60$ & $-16.66$ & $-24.34$ & $-27.82$ \\
Genie LMMSE reference~\cite{kotecha2004transmit} & $-9.87$ & $-17.11$ & $-24.96$ & $-33.62$ \\
Blind AG-PSWF-CE & $\underline{-6.51}$ & $\underline{-15.15}$ & $\underline{-22.97}$ & $\underline{-31.15}$ \\
Known-$W$ AG-PSWF-CE & $\mathbf{-8.82}$ & $\mathbf{-16.15}$ & $\mathbf{-24.00}$ & $\mathbf{-32.21}$ \\
    \bottomrule
  \end{tabular}}
\end{table}

For $24\times24$ arrays (Table~\ref{tab:24}; here our SNR axis is $13.62$~dB above that of~\cite{zhu2024mimo}) the Slepian transition is sharper and the discarded modes hold less energy. The $\varepsilon$-Oracle is then $0.3$ to $0.5$~dB better than Known-$W$ AG-PSWF-CE at $10$ and $20$~dB, and its truncation floor appears only at $30$~dB, where AG-PSWF-CE is $4.4$~dB better. Without covariance knowledge, AG-PSWF-CE improves on the stratified known-$\mathcal{A}$ PSWF-CE by $0.4$ to $2.2$~dB up to $20$~dB and by $9.0$~dB at $30$~dB, and blind AG-PSWF-CE improves on blind PSWF-CE by $5.8$ to $16.7$~dB.

\section{Discussion and Limitations}
\label{sec:limits}

\emph{What the results say.} The three components matter in different regimes. At moderate SNR the gain over PSWF-CE comes mostly from where the pilots put their energy. The core-to-boundary probes measure the strongest modes at high in-band SNR, and SBL on the same pilots matches AG-PSWF-CE at $0$~dB and stays within $1.8$~dB of it at $10$ and $20$~dB (Sections~\ref{sec:ablation} and~\ref{sec:sbl}). At high SNR the Slepian prior and the greedy schedule remove the truncation floor, and they do so only together. The bandwidth estimate is the least important component: near the reference bandwidth a fixed $W_{\mathrm{ref}}$ does as well or better, and the estimate pays off when the bandwidth varies and the SNR is high (Section~\ref{sec:gain}). In the blind setting the NMSE gains translate into rate gains of $0.7$ to $1.1$~bit/s/Hz with an ideal receiver and $1.0$ to $2.7$~bit/s/Hz with a mismatched linear receiver. With known support the benefit is the removal of the floor, and the rate is the same as with a stratified known-$\mathcal{A}$ PSWF-CE (Section~\ref{sec:rate}).

\emph{Prior and model.} In the nominal model of~\cite{zhu2024mimo}, $\mathbf{S}_W$ is within $3.1\%$ of the true covariance up to scale, so ``no covariance knowledge'' means a structural prior that is correct for this model. When the covariance departs strongly from $\mathbf{S}_W$ (large $\Gamma$ or a non-flat spectrum, Fig.~\ref{fig:robust}), an estimator with the true covariance is the better choice, and on wide-spread NLOS CDL profiles no estimator does well with $40$ pilots (Section~\ref{sec:cdl}).

\emph{Open issues.} The detect-then-adapt rule of Section~\ref{sec:ext} costs nothing on centred channels and recovers $10$ to $16$~dB at $20$ to $30$~dB when the shifted support still overlaps the centred probes. It remains far behind a known-interval estimator, however, fails at low SNR and misses supports far from the centre, so a centre estimator that works at all SNRs is still missing. The bandwidth margin created by the unscaled likelihood (Table~\ref{tab:lik}) depends on the ratio of the channel power to $\mathrm{tr}(\mathbf{S}_W)$, so a principled margin would be preferable. For very narrow bands the blind estimator relies on the lower end of its bandwidth grid and fails at low SNR (Section~\ref{sec:robust}). A wrong noise variance can cost several dB at $0$~dB (Table~\ref{tab:snrerr}), while estimating it costs about $1$~dB (Section~\ref{sec:ext}).

\emph{Model scope.} All results on channel estimation are for far-field propagation and ULAs without mutual coupling (cf.~\cite{kolomvakis2024mutual}), and DPSS pilots need fully digital precoders and combiners that can set amplitudes. The rates of Section~\ref{sec:rate} rank the estimators but are not bounds on the achievable rate under imperfect CSI: the ideal receiver is genie-aided, the mismatched rate assumes decoding at the true SINR, and neither includes the cost of receiver-side training beyond $\hat{\mathbf{H}}$.

\emph{Summary of limitations.} Three limitations matter most when interpreting the results. First, the Slepian prior relies on a concentrated and roughly flat angular spectrum. The distance to an estimator that knows the covariance grows when the wavenumber components are strongly correlated or the scattering is strongly non-uniform, and the gain over PSWF-CE disappears when the spectrum fills most of the band. Second, the blind estimator assumes a centred support and a reasonably accurate SNR. The detection and noise-estimation procedures of Section~\ref{sec:ext} relax both assumptions only in part, and their accuracy depends on the available pilots. Third, the formulation covers far-field propagation, ULAs and fully digital beamforming with amplitude control; its use with near-field propagation, planar arrays, mutual coupling or hybrid architectures has not been established. Future work should address adaptive covariance models, more robust joint estimation of bandwidth, centre and noise variance, and pilot design under hardware constraints. Validation on measured channels is needed to establish how general the approach is in practice.

\section{Conclusion}
\label{sec:conclusion}
This paper presented AG-PSWF-CE, an adaptive Bayesian estimator for far-field wavenumber-bandlimited MIMO channels. By keeping the complete DPSS basis and using the concentration eigenvalues as prior variances, it avoids the error floor caused by hard basis truncation. The greedy pilot allocation exploits the unequal contributions of the spatial modes, and the core-to-boundary probes serve bandwidth inference and channel acquisition at the same time.

On the nominal channels the blind estimator improves on the published PSWF-CE code by $3.7$ to $18.3$~dB at $0$ to $30$~dB SNR ($3.0$ to $17.0$~dB with a common likelihood scaling), and with known bandwidth it comes within $0.7$~dB of a genie reference. The ablation shows that the core-to-boundary probes dominate the gain at moderate SNR, whereas the Slepian prior and the pilot allocation are complementary and remove the floor only together at high SNR. The 3GPP CDL experiments set the range of application: the gain is about $1$ to $4$~dB for LOS and narrow-spread profiles and vanishes for wide-spread NLOS profiles.

Concentration eigenvalues are thus useful beyond basis truncation, as a source of prior information and as a guide for pilot design, provided that the channel is spatially concentrated. Future research will address more general covariance models, robust estimation of bandwidth, centre and noise variance, near-field propagation, hybrid architectures and validation on measured channels.

\appendices
\section{Details of the Simulation Setup}
\label{app:setup}
This appendix collects setup details that Section~\ref{sec:results} refers to.

\emph{Trials and seeds.} The default of $500$ paired trials per point is reduced to $300$ in Sections~\ref{sec:sbl}, \ref{sec:robust} and~\ref{sec:snrerr} and for most points of Section~\ref{sec:ext}, and to $200$ for $24\times24$. Every point has its own fixed seed, so a nominal point that appears in several tables can differ between them by up to $0.3$~dB (e.g., blind PSWF-CE at $10$~dB with $N_{\mathrm{P}}=40$: $-3.73$ to $-4.05$~dB).

\emph{Validation of the baseline port.} On $600$ channels the Python port of \texttt{MIMO-BWest-PSWF}, fed the pilots drawn by the MATLAB code (R2026b), reproduces its NMSE to within $10^{-14}$ and its bandwidth estimates exactly. In addition, the archive of~\cite{zhu2024mimo} stores the NMSE of blind PSWF-CE for $24\times24$ arrays and $120$ pilots ($100$ trials); at the SNRs that correspond to our $10$, $20$ and $30$~dB it gives $-4.5$, $-12.1$ and $-14.8$~dB, and our port gives $-4.6$, $-11.8$ and $-14.5$~dB on our channels, each within the $95\%$ CI.

\emph{Confidence-interval widths.} The largest $95\%$ CI half-widths are $0.43$~dB in Table~\ref{tab:snr} ($0.93$~dB for i.i.d.\ selection), $0.57$~dB in Table~\ref{tab:pilots}, $0.73$~dB in Table~\ref{tab:24} ($1.46$~dB for i.i.d.\ selection), $1.15$~dB in Table~\ref{tab:snrerr} and $1.05$~dB in Table~\ref{tab:sbl}.

\section{Margin, Grid and Power-Estimate Controls}
\label{app:controls}
This appendix gives the individual controls behind the summary ``Margin and grid'' in Section~\ref{sec:gain}. Giving blind PSWF-CE a bandwidth margin by multiplying its estimate by $1.25$ or $1.5$ (not part of the code of~\cite{zhu2024mimo}) changes its NMSE by at most $0.5$~dB up to $20$~dB and helps only at $30$~dB ($2.5$~dB with a factor $1.25$). A likely reason is that a wider band adds retained modes, which its random, repeated pilot pairs do not cover. The code of~\cite{zhu2024mimo} improves substantially only when its prior is restricted to the retained subspace, its pilot pairs are stratified and its likelihood is replaced at the same time ($2.6$ and $5.2$~dB at $10$ and $20$~dB; step-by-step results in the code repository). Running blind PSWF-CE on the AG grid changes its NMSE by at most $0.1$~dB up to $20$~dB ($1.3$~dB at $30$~dB). Running Algorithm~\ref{alg:ag} on the grid of~\cite{zhu2024mimo} costs $1.2$~dB at $0$~dB and at most $0.15$~dB at higher SNR. Blind PSWF-CE also uses more Stage-1 probes ($10$ against $8$). Estimating $\eta$ jointly with $W$ by ML, which removes the need for power knowledge, and applying the best margin $\kappa=1.1$ ($\hat W\leftarrow\kappa\hat W$; $\kappa\in\{1.0,1.1,1.2,1.3\}$ in the code repository) is $0.4$ to $1.0$~dB worse than Algorithm~\ref{alg:ag}.

\section*{Data Availability}
The Python code of AG-PSWF-CE and of the experiments, the unit tests, the seed registry, the per-trial results of all methods, and the MATLAB scripts that generate the 3GPP CDL channels are available at \url{https://github.com/Quang61123/ag-pswf-ce}. The script \texttt{reproduce\_all.py} runs the unit tests and regenerates the experimental results, the summary tables (as CSV files) and the figures. The exception is blind PSWF-CE: the MATLAB code of~\cite{zhu2024mimo} and our Python port of it are not redistributed, so the repository contains the stored per-trial results of this baseline and a link to the original package.

\section*{Acknowledgments}
Claude (Anthropic) was used to assist with literature review, 
research gap identification, Python and MATLAB code refinement, 
and manuscript editing. The authors defined the research problem, 
directed the research, and reviewed and verified the AI-assisted 
outputs. The authors take full responsibility for the scientific 
integrity, accuracy, and content of this article.

\end{document}